\newif\ifpdflatex    % toggle between pdf and ps images
\pdflatextrue           % use with pdflatex (plat.sh)
\documentclass[fleqn,usenatbib,useAMS,twocolumn]{aastex}
\makeatletter
\@ifundefined{NR@label@copy}{}{\let\label\NR@label@copy\let\ltx@label\label}
\makeatother
\usepackage{silence}
\usepackage{amsmath,amssymb,amsbsy,esint}
\usepackage{graphicx}
\usepackage{xurl}
\usepackage{bm}
\usepackage{xspace}
\usepackage{color}
\usepackage{booktabs}
\usepackage[flushleft]{threeparttable}
\usepackage[T1]{fontenc}
\usepackage{ae,aecompl}
\usepackage{upgreek}
\hypersetup{colorlinks=true, linkcolor=blue, citecolor=blue, urlcolor=blue}
\usepackage{afterpage}  % preamble

\def\lesssim{\mathrel{\hbox{\rlap{\hbox{\lower5pt\hbox{$\sim$}}}\hbox{$<$}}}}
\def\gtrsim{\mathrel{\hbox{\rlap{\hbox{\lower5pt\hbox{$\sim$}}}\hbox{$>$}}}}
\def\kms{{\rm km\,s$^{-1}$}\xspace}

\def\til{\raise.17ex\hbox{$\scriptstyle\mathtt{\sim}$}}

\definecolor{coral}{rgb}{1.0, 0.498, 0.314}

\def\apjl{ApJ}%
\def\apjs{ApJS}%
\def\aap{A\&A}%
\shorttitle{Progenitor System of SN\,I\MakeLowercase{a}-CSM 2026\MakeLowercase{sqf}}
\shortauthors{}

\begin{document}
\title{A Luminous Common-Envelope Progenitor Candidate for the Type Ia-CSM SN 2026sqf}
\def\ciera{Center for Interdisciplinary Exploration and Research in Astrophysics (CIERA), Northwestern University, Evanston, IL 60201, USA}
\def\northwestern{Department of Physics and Astronomy, Northwestern University, Evanston, IL 60201, USA}

\author[0009-0005-8230-030X]{Aswin~Suresh}
\affil{\northwestern}
\affil{\ciera}

\author[0000-0002-5740-7747]{Charles~D.~Kilpatrick}
\affil{\ciera}

\author[0000-0002-3934-2644]{Wynn~V.~Jacobson-Gal\'{a}n}
\altaffiliation{NASA Hubble Fellow}
\affil{Cahill Center for Astrophysics, California Institute of Technology, MC 249-17, 1216 E California Boulevard, Pasadena, CA, 91125, USA}

\author[0000-0002-6012-2136]{Hila Glanz}
\affiliation{Cahill Center for Astrophysics, California Institute of Technology, MC 249-17, 1216 E California Boulevard, Pasadena, CA, 91125, USA}

\author[0000-0002-5025-4645]{Alexa~C.~Gordon}
\altaffiliation{Brinson Prize Fellow}
\affiliation{Cahill Center for Astrophysics, California Institute of Technology, MC 249-17, 1216 E California Boulevard, Pasadena, CA, 91125, USA}

\author[0000-0003-2877-5935]{Anan Lu}
\affiliation{Department of Physics \& Astronomy, University of British Columbia, 6224 Agricultural Road, Vancouver, BC V6T 1Z1, Canada}

\author[0000-0001-5033-7208]{Woorak Choi}
\affiliation{Department of Physics and Astronomy, McMaster University, Hamilton, ON L8S 4M1, Canada}

\author[0000-0003-4932-9379]{Timothy A. Davis}
\affiliation{Cardiff Hub for Astrophysics Research \& Technology, Department of Physics \& Astronomy, Cardiff University, Queens Buildings, The Parade, Cardiff, CF24 3AA, UK}
\author[0000-0002-8989-0542]{Kishalay De}
\affiliation{Columbia Astrophysics Laboratory, Columbia University, 538 West 120th Street 704, MC 5255, New York, NY, 10027, USA}
\affiliation{Center for Computational Astrophysics, Flatiron Research Institute, 162 5th Ave, New York, NY, 10010, USA}

\author[0000-0001-7081-0082]{Maria R. Drout}
\affiliation{David A. Dunlap Department of Astronomy \& Astrophysics, University of Toronto, 50 St. George St., Toronto, ON M5S 3H4, Canada}

\author[0000-0002-1125-9187]{Daichi Hiramatsu}
\affiliation{Department of Astronomy, University of Florida, Bryant Space Science Center, Gainesville, FL 32611-2055, USA}

\author[0000-0003-2758-159X]{Viraj Karambelkar}
\altaffiliation{NASA Hubble Fellow}
\affiliation{Columbia Astrophysics Laboratory, Columbia University, 538 West 120th Street 704, MC 5255, New York, NY, 10027, USA}

\author[0000-0003-3108-1328]{Lindsey~A.~Kwok}
\altaffiliation{NASA Hubble Fellow}
\affiliation{\ciera}

\author[0000-0003-2475-124X]{Allison W. S. Man}
\affiliation{Department of Physics \& Astronomy, University of British Columbia, 6224 Agricultural Road, Vancouver, BC V6T 1Z1, Canada}

\author[0000-0001-9515-478X]{Adam A. Miller}
\affiliation{\northwestern}
\affiliation{\ciera}
\affiliation{NSF-Simons AI Institute for the Sky (SkAI), 172 East Chestnut Street, Chicago, IL 60611, USA}

\author[0000-0002-5683-2389]{Nabeel Rehemtulla}
\affiliation{\northwestern}
\affiliation{\ciera}
\affiliation{NSF-Simons AI Institute for the Sky (SkAI), 172 East Chestnut Street, Chicago, IL 60611, USA}

\author[0000-0002-4410-5387]{Armin~Rest}
\affil{Space Telescope Science Institute, 3700 San Martin Drive, Baltimore, MD 21218, USA}
\affil{Physics and Astronomy Department, Johns Hopkins University, Baltimore, MD 21218, USA}

 \author[0000-0003-4725-4481]{Sam Rose} 
\affiliation{Cahill Center for Astrophysics, California Institute of Technology, MC 249-17, 1216 E California Boulevard, Pasadena, CA, 91125, USA}

\author[0000-0002-5748-4558]{Kirsty Taggart}
\affiliation{Universities Space Research Association, 320 Sparkman Drive, Huntsville, AL 35805, USA}

 \author[0000-0002-1481-4676]{Samaporn~Tinyanont}
\affil{National Astronomical Research Institute of Thailand, 260 Moo 4, Donkaew, Maerim, Chiang Mai, 50180, Thailand}

\author[0000-0003-2132-5632]{Selçuk Topal}
\affiliation{Department of Physics, Van Yüzüncü Yıl University, Van, 65080, Turkey}

\author[0000-0002-6347-3089]{Daichi Tsuna}
\affiliation{Center for Astrophysics $|$ Harvard \& Smithsonian, 60 Garden St, Cambridge, MA 02138, USA}   

\correspondingauthor{Aswin~Suresh}
\email{AswinSuresh2029@u.northwestern.edu}
\shortauthors{Suresh et al.}

\begin{abstract}
We present an analysis of the candidate progenitor system of SN\,2026sqf in NGC\,3310 ($d\sim18\,{\rm Mpc}$), the nearest Type Ia supernova (SN) interacting with circumstellar material (CSM) to date and the first with a directly detected candidate progenitor system. Pre-explosion {\it James Webb Space Telescope} imaging of NGC\,3310, 0.3--$2.2\,{\rm yr}$ before explosion, reveals a luminous, red point source with a rising spectral energy distribution (SED) from 1.5--18\,${\rm \mu m}$. Modeling the SED with {\tt DUSTY}, we find extended ($r\sim10^{16\text{--}17}\,{\rm cm}$) dust with a declining dust mass-loss history over the last $\sim400\,{\rm yr}$, heated by a $\sim4500\,{\rm K}$, $5\times10^4\,{L_{\odot}}$ central source. If formed by steady stellar winds, the dust could lie in two shells, with $\gtrsim98\%$ of the mass in an outer shell beginning at $\sim10^{16}\,{\rm cm}$. These properties are peculiar for single asymptotic giant branch (AGB) stars, which are generally fainter and cooler, and are instead reminiscent of the dusty remnants of stellar mergers. We propose that months before explosion the progenitor was an inflated common envelope of a white dwarf (WD) and AGB star, or possibly the merged remnant of a hot AGB core and a WD. A bound or ejected common envelope could supply the confined CSM inferred from early spectra, offering new ways to understand this class of transient from pre- and post-explosion observations.
\end{abstract}

\date{Last updated \today; in original form \today}

\section{Introduction}
\label{sec:intro}

A peculiar subclass of Type Ia supernovae (SNe) interacting with significant masses of circumstellar material (CSM) is termed SNe\,Ia-CSM \citep{Silverman2013}. Type Ia-CSM SNe represent a rare class of stellar explosions, estimated to make up $\sim$0.02--0.2\% of Type Ia SNe overall \citep{Sharma2023, Silverman2013}. Observationally, SNe\,Ia-CSM are spectroscopically similar to both Type Ia SNe and narrow-line Type IIn SNe, which show narrow Balmer features from interaction with hydrogen-rich, confined CSM \citep{Schlegel1990, Filippenko97, Smith2017, Hiramatsu2026}. Near maximum light, SNe\,Ia-CSM show \ion{Fe}{3}, \ion{Si}{2}, and \ion{S}{2} features that typically match 91T-like SNe\,Ia, which arise from the thermonuclear explosions of white dwarfs (WDs), but diluted by a continuum from ejecta--CSM interaction \citep{Hamuy2003, Deng2004, Silverman2013}. While the CSM in Type IIn SNe is thought to originate from extreme, possibly episodic mass loss of a massive star progenitor \citep{Smith2014, Moriya2014, Kilpatrick2026}, the corresponding scenario for SNe Ia-CSM is unclear \citep{Maoz2014}. 
 
The extensive CSM ($0.06$--$5\,M_{\odot}$; \citealt{Sharma2023, Dilday2012, Wang2024}) surrounding SNe\,Ia-CSM requires substantial mass loss shortly before explosion. This has most often been attributed to the single degenerate (SD) channel, in which a carbon-oxygen (CO) WD accretes from a non-degenerate companion and explodes near the Chandrasekhar mass ($M_{\rm ch}$; \citealt{Whelan1973, Nomoto1984}), though the explosion channel remains debated \citep{Kashi2011, Soker2013, Meng2017, Hiramatsu2026arXiv261114620H}. In this picture, the companion star supplies the confined CSM through winds, mass transfer, and/or common envelope (CE) evolution, producing the long, interaction-powered light curves. The significant high-energy radiation produced in the shock from this interaction has the added effect of reheating the SN ejecta, resulting in the strong resemblance between SNe\,Ia-CSM and the high-ionization features observed in SN\,1991T \citep{Silverman2013,Kilpatrick2015}.

Despite their limited volumetric rate ($29^{+27}_{-21}$\,Gpc$^{-3}$\,yr$^{-1}$; \citealt{Sharma2023}), their high luminosities have produced a moderately large observed population of $\sim50$ SNe\,Ia-CSM with detailed optical light curves and spectra \citep{Sharma2023,Hiramatsu2026arXiv261114620H}. Analysis of PTF\,11kx found multiple shells of CSM from late-time interaction, interpreted to be built from recurrent novae from a symbiotic nova progenitor system \citep{Dilday2012}. Analysis of SN\,2018evt found a declining dust mass-loss history with significant dust mass concentrated further out from the explosion \citep{Wang2024}. Several SNe Ia-CSM, such as SN\,2002ic, SN\,2018evt and SN\,2020uem, also show evidence for significant asymmetries traced by spectropolarimetry as well as H$\alpha$ and He\,{\small I} line profiles, which could result from a disk-like or toroidal CSM formed as a result of binary interactions \citep{Wang2004, Yang2023, Uno2023a, Uno2023b}. Recently, \citet{Hiramatsu2026arXiv261114620H} presented a uniform analysis of 50 SNe Ia-CSM light curves and found that the underlying SNe Ia subtypes range from faint 1991bg-like events to luminous 1991T-like events, with an order-of-magnitude spread in peak luminosities and rise and decline timescales. Thus, a progenitor model would need to explain a wide range of CSM masses (0.06--5\,$M_{\odot}$) and dust masses ($10^{-4}$--$10^{-2}\,M_{\odot}$), mass-loss histories ($\dot{M}\sim10^{-4}$--$0.1\,M_{\odot}\,{\rm yr}^{-1}$) and asymmetries (polarimetry, line profiles, and/or variable absorption pointing to possibly clumpy, disk-like inner CSM) implied by SN\,Ia-CSM observations \citep{Patat2007, Hiramatsu2026arXiv260712040H, Mo2025}. 

Directly detected stellar progenitors to SNe in archival pre-explosion imaging are one of the strongest pieces of evidence used to validate explosion mechanisms and stellar evolution pathways leading to the SN zoo \citep{Gilmozzi1987, Smartt09, Smartt2015, VanDyk2017}. The direct detection of progenitors and predicted surviving companions of SNe Ia remains elusive despite deep follow-up. Pre-explosion {\it Hubble Space Telescope (HST)} imaging of the explosion sites of normal SNe\,Ia, SN\,2011fe and SN\,2014J rules out red giant companions and some He-star donors \citep{Li2011, Kelly2014}. Lower-mass companions ($\lesssim1$--$2\,{M_{\odot}}$) are generally unconstrained \citep{Tucker2024}. The only SN resulting from a WD explosion with pre-explosion detections is the Type Iax SN\,2012Z (faint thermonuclear SNe thought to result from partial deflagration), whose luminous, blue progenitor system was interpreted as a He-star companion to the exploding WD \citep{McCully2014, McCully2022}. Hence, SNe Ia-CSM, which show extended CSM that is difficult to produce from double WD mergers, are promising signposts of alternative explosion models and have a higher likelihood of showing a relatively massive stellar companion in young stellar populations \citep{Silverman2013, Sharma2023}. 

In this paper, we present a detailed characterization of the directly detected candidate progenitor system of the nearest SN Ia-CSM to date: SN\,2026sqf in the starburst spiral galaxy NGC\,3310  \citep[$d\sim17.8\,{\rm Mpc}$;][]{Rehemtulla2026, Szalai2026, Meza-Retamal2024}. Pre-explosion imaging by the {\it James Webb Space Telescope} (\textit{JWST}) four months before the SN (Near Infrared Camera; NIRCam imaging) and two years before the SN (Mid-Infrared Instrument; MIRI imaging) reveals a luminous, extremely dusty source, previously reported in \citet{Szalai2026}, coincident with the SN location. 

This paper is organized as follows: we summarize the pre- and post-explosion observations, photometry, and progenitor system identification of SN\,2026sqf in Section \ref{sec:obs}. We present the spectroscopic classification of SN\,2026sqf as a Type Ia-CSM and estimate host extinction in Section~\ref{sec:class}. In Section~\ref{sec:progenitor}, we model the spectral energy distribution (SED) of the progenitor system using the radiative transfer code {\tt DUSTY} and present its physical properties, dust density profile, and dust mass-loss history as traced by the {\it JWST} observations, as well as caveats on the SED modeling and potential departures from spherical dust symmetry. We interpret the progenitor system and contrast explosion mechanisms for SN\,2026sqf in Section~\ref{sec:discussion}. Finally, we summarize and conclude in Section \ref{sec:conclusions}.

\section{Observations}
\label{sec:obs}

SN\,2026sqf occurred in NGC\,3310, for which we adopt the redshift-independent distance of $17.8\pm0.6$~Mpc \citep{Rehemtulla2026}. This distance was calculated by \citet{Meza-Retamal2024} for Type~{II-P} SN\,2021gmj in the same galaxy using the expanding photosphere method \citep{Kirshner1974}. The discovery of SN\,2026sqf was reported on 2026 July 8, three days after the last published non-detection \citep{Wiggins26,Majumdar26,Midavaine26,Rehemtulla2026}. The explosion site is covered by post-explosion \textit{HST}/WFC3 imaging and by a 32~yr baseline of pre-explosion \textit{HST}, JWST/NIRCam, and JWST/MIRI frames, which we describe below. Magnitudes throughout this paper are reported on the AB system.

\subsection{Pre-explosion \textit{HST}, NIRCam, and MIRI Imaging}

Archival \textit{HST} coverage of the SN\,2026sqf site spans WFPC2 (GO-5479, GO-6639, GO-8645; 1994--2000), ACS/WFC (GO-9892 in 2003 and SNAP-17070 in 2023), and WFC3/UVIS (GO-16691 in 2021 and GO-17506 in 2024). JWST/NIRCam observed NGC~3310 on 2026 March 20 (GO-9246; PI: Anan Lu), 110~days before discovery, in F150W, F164N, F187N, F200W, F300M, F335M, F430M, and F405N. JWST/MIRI observed the field on 2024 April 12 (GO-3295; PI: David Sand), 2.24~yr before discovery, in F560W, F770W, F1000W, F1130W, F1280W, F1500W, F1800W, F2100W, and F2550W.  We indicate all epochs and filters that fall on the SN position in Tables~\ref{tab:hst} and \ref{tab:jwst}.

\begin{figure*}
\centering
\includegraphics[width=\textwidth]{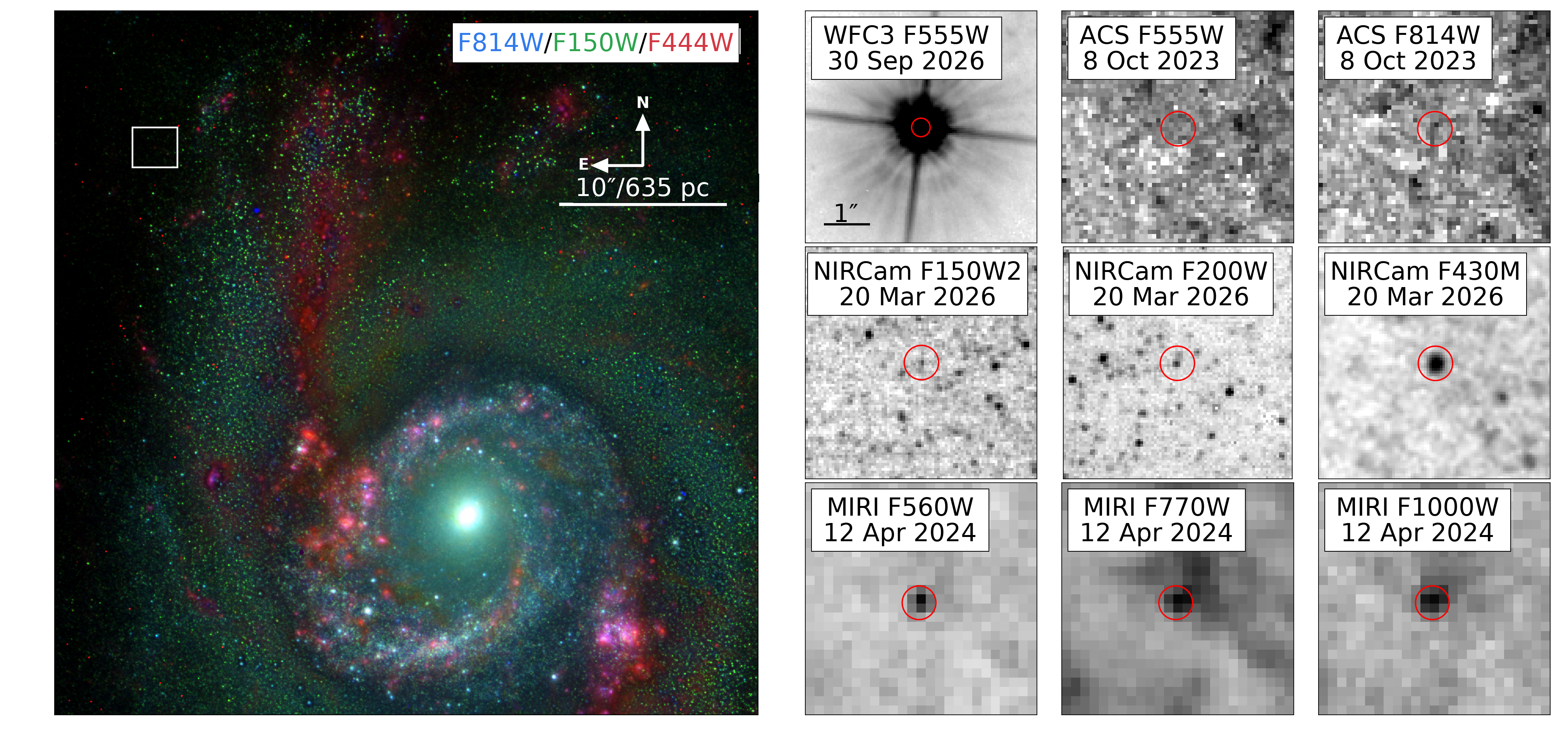}
\caption{Left: color mosaic of NGC~3310 with ACS/WFC F814W, NIRCam F150W, and NIRCam F444W mapped to blue, green, and red. The white box marks SN~2026sqf. Right: $5{\arcsec}$ grayscale cutouts at that position. The first panel is the GO-18008 WFC3/F555W image of the SN; the remaining panels are pre-explosion ACS F555W and F814W, NIRCam F150W2, F200W, and F430M, and MIRI F560W, F770W, and F1000W. The red circle is the wing-PSF centroid from the WFC3 follow-up visit after registration onto the NIRCam F150W2 grid.}
\label{fig:rgb}
\end{figure*}

\begin{figure}
\centering
\includegraphics[width=\columnwidth]{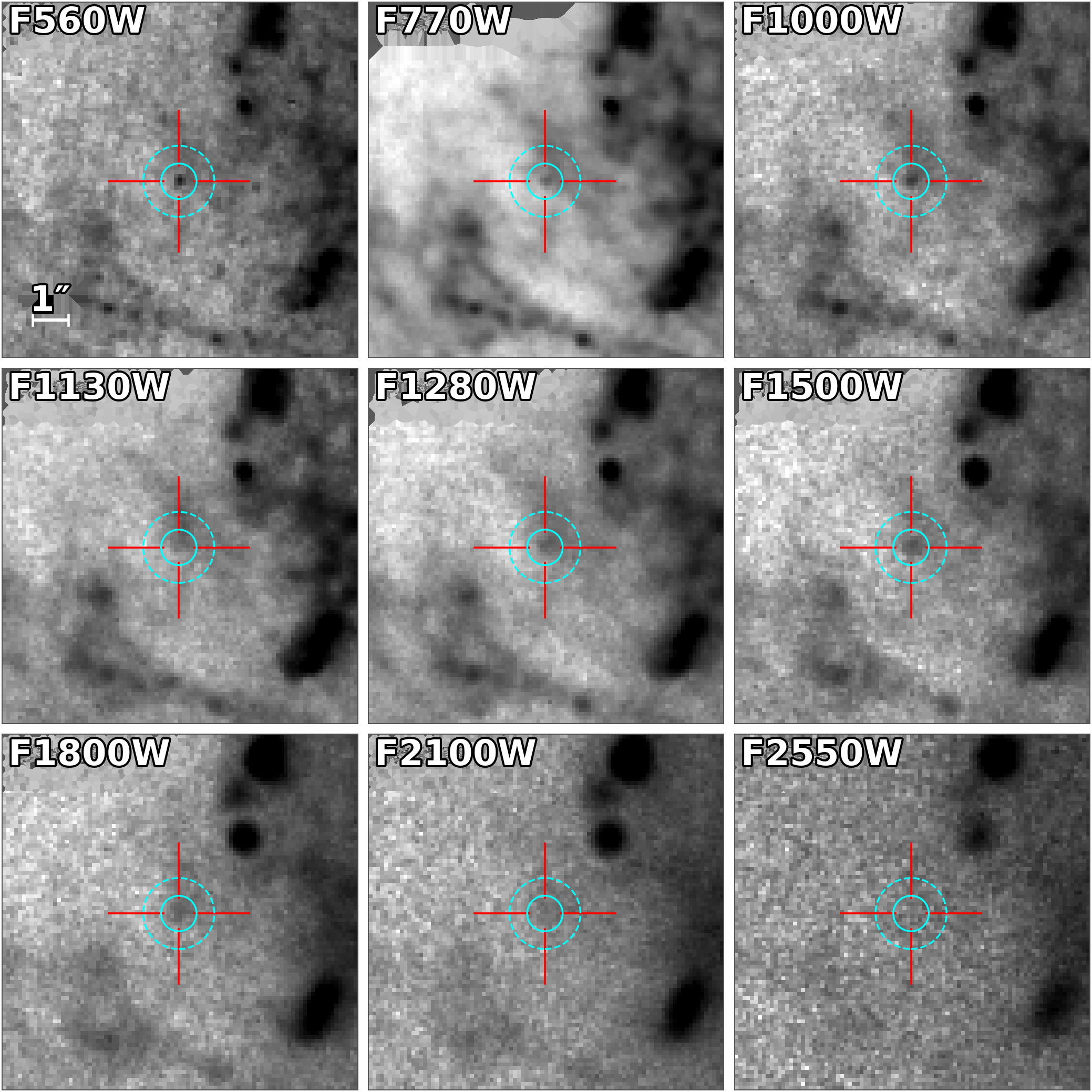}
\caption{MIRI Level-3 cutouts of the SN~2026sqf site in every imager wide band from the GO-3295 visit. North is up, and east is left. The reticle is the NIRCam F150W2 counterpart position after the frames were placed on the same WCS as Figure~\ref{fig:rgb}. A point source is visible through F1800W and is no longer detected at F2100W and F2550W.}
\label{fig:miri}
\end{figure}

Figure~\ref{fig:rgb} shows the SN in a three-color mosaic of NGC~3310 and shows cutouts of the follow-up WFC3 frame together with the deepest pre-explosion optical, NIRCam, and MIRI stamps. Figure~\ref{fig:miri} shows an image in every available MIRI band at the same location.

We processed all visits through \texttt{jwst123} \citep{Suresh2026}. We perform relative and Gaia-frame astrometry using JHAT \citep{Rest23}. We drizzle \textit{HST} mosaics with \texttt{astrodrizzle} \citep{Hoffmann21}, and build NIRCam and MIRI mosaics with the JWST Science Calibration Pipeline \citep{Bushouse25}. We use a deep NIRCam F150W2 stack as a common reference image for astrometric alignment and photometry. Internal JHAT residuals from relative alignment are 5--20~mas between overlapping frames and $\approx$30~mas in the Gaia astrometric frame.

\subsection{Post-explosion \textit{HST} Imaging}
\label{sec:posthst}

Program HST-GO-18008 (PI Charles Kilpatrick) observed the SN on 2026 September 30 with WFC3/UVIS in F555W. The visit used the UVIS2-C1K1C-SUB subarray and $19\times 30$~s dithered reads (570~s total). We reduced the charge-transfer-efficiency (CTE)-corrected \texttt{flc} files using the same drizzle and alignment configuration described above. The SN is saturated at the PSF core in every readout, and so we measure its centroid using the unsaturated wings as described below (Section \ref{ssec: align}). Reconstructing the flux from an annulus on the PSF wings gives $m_{\rm F555W}=12.73\pm 0.05$~mag, where the uncertainty is dominated by the saturated-core correction rather than photon noise.

\subsection{DOLPHOT Catalogs and Warm-start Photometry}
\label{sec:phot}

We measure science photometry on individual flux-calibrated Level-2 frames. For NIRCam, we follow methods described in \citet{Suresh2026}: we run {\tt DOLPHOT} \citep{Dolphin16} on the 80 aligned Level-2 (\texttt{*.cal}) images with the F150W2 mosaic as the reference image, following the \citet{Weisz24} NIRCam {\tt DOLPHOT} parameter set, \texttt{Align=4}, and \texttt{Rotate=1}. We fit short wavelength (SW) and long wavelength (LW) frames in one catalog so that red, dust-obscured stars remain in the source list even when they are weak at $<2\,\mu$m. We keep objects with type $\le 2$, S/N~$\ge 5$, $\mathrm{sharpness}^{2}\le 0.04$, and crowding $\le 1.5\,{\rm mag}$. This NIRCam catalog serves as the parent source list for every subsequent measurement.
 
We measure {\it HST} fluxes for the same stars at the NIRCam source positions by running {\tt DOLPHOT} in ``warmstart'' mode, wherein it skips the source detection step and measures fluxes directly for the sources in the input list. On the \textit{HST} \texttt{flc}/\texttt{c0m} frames, we use \texttt{Force1=1} and \texttt{Align=0}, so {\tt DOLPHOT} samples the optical PSF at the NIRCam coordinates without re-centroiding. We shift the WFPC2 VEGAMAG values to AB with standard zero-point offsets, and place ACS and WFC3 instrumental magnitudes on the AB system using \texttt{PHOTFLAM}/\texttt{PHOTPLAM} zero points from the science headers.  For the MIRI fluxes, we describe our forced photometry procedure below after identification of the pre-explosion counterpart in Section~\ref{sec:miri-phot}.

\begin{deluxetable}{lcccc}
\tablecaption{\textit{HST} Photometry of SN~2026sqf and its Pre-explosion Counterpart\label{tab:hst}}
\tablehead{
\colhead{MJD} & \colhead{Instrument} & \colhead{Filter} & \colhead{Magnitude} & \colhead{Uncertainty} \\
\colhead{} & \colhead{} & \colhead{} & \colhead{(AB mag)} & \colhead{(mag)}
}
\startdata
49508.856 & WFPC2 & F606W & $>$24.78 & -- \\
50520.426 & WFPC2 & F336W & $>$23.36 & -- \\
50520.440 & WFPC2 & F814W & $>$24.11 & -- \\
50520.448 & WFPC2 & F439W & $>$23.22 & -- \\
51799.996 & WFPC2 & F300W & $>$24.18 & -- \\
51800.002 & WFPC2 & F814W & $>$23.74 & -- \\
52933.702 & ACS/WFC & F625W & $>$24.89 & -- \\
52933.709 & ACS/WFC & F658N & 23.49 & 0.28 \\
59574.770 & WFC3/UVIS & F814W & $>$25.52 & -- \\
59574.776 & WFC3/UVIS & F625W & 25.83 & 0.33 \\
60225.457 & ACS/WFC & F814W & $>$23.58 & -- \\
60225.463 & ACS/WFC & F555W & $>$25.66 & -- \\
60583.417 & WFC3/UVIS & F275W & $>$25.03 & -- \\
60583.426 & WFC3/UVIS & F555W & $>$26.39 & -- \\
61313.919\tablenotemark{a} & WFC3/UVIS & F555W & 12.73 & 0.05 \\
\enddata
\tablenotetext{a}{Post-explosion photometry of SN~2026sqf ({\it HST} GO-18008). All other rows are forced/warmstart measurements at the NIRCam counterpart position.}
\tablecomments{MJD is the start of each visit. Non-detections are $3\sigma$ upper limits.}
\end{deluxetable}

\begin{deluxetable}{ccccc}
\tablecaption{JWST Photometry of the SN~2026sqf Pre-explosion Counterpart\label{tab:jwst}}
\tablehead{\colhead{MJD} & \colhead{Instrument} & \colhead{Filter} & \colhead{Magnitude} & \colhead{Uncertainty} \\
\colhead{} & \colhead{} & \colhead{} & \colhead{(AB mag)} & \colhead{(mag)}}
\startdata
60412.206 & MIRI & F560W & 23.01 & 0.18 \\
60412.212 & MIRI & F770W & 22.32 & 0.42 \\
60412.219 & MIRI & F1000W & 22.05 & 0.20 \\
60412.225 & MIRI & F1130W & $>$20.81 & -- \\
60412.231 & MIRI & F1280W & 21.49 & 0.30 \\
60412.237 & MIRI & F1500W & 21.10 & 0.24 \\
60412.243 & MIRI & F1800W & 20.60 & 0.31 \\
60412.249 & MIRI & F2100W & $>$19.80 & -- \\
60412.256 & MIRI & F2550W & $>$19.57 & -- \\
61119.659 & NIRCam & F187N & 24.32 & 0.06 \\
61119.659 & NIRCam & F405N & 23.51 & 0.04 \\
61119.682 & NIRCam & F164N & 25.18 & 0.22 \\
61119.682 & NIRCam & F335M & 23.88 & 0.02 \\
61119.697 & NIRCam & F150W & 25.22 & 0.04 \\
61119.697 & NIRCam & F430M & 23.60 & 0.04 \\
61119.707 & NIRCam & F200W & 24.72 & 0.03 \\
61119.707 & NIRCam & F300M & 24.10 & 0.03
\enddata
\tablecomments{MJD is the start of each filter sequence. NIRCam magnitudes are from the combined SW+LW DOLPHOT catalog. MIRI magnitudes are warm-start/forced photometry at the same NIRCam coordinates. Limits are $3\sigma$. HST and NIRCam photometry are from \texttt{dolphot}. MIRI photometry is \texttt{starbug2} aperture photometry with uncertainties estimated using injection recovery.}
\end{deluxetable}

\subsection{PAH Emission Surrounding the Progenitor in MIRI Imaging}\label{sec:miri-phot}

MIRI imaging shows an extended cloud of dust emission in the immediate neighborhood of the SN\,2026sqf progenitor system ($\sim600\,{\rm pc}$; Figure \ref{fig:miri}). This dust emission is particularly strong in F770W and F1130W (1.6 and 3.2\,MJy\,sr$^{-1}$, compared to 1.0\,MJy\,sr$^{-1}$ in F1000W), indicating that it is likely originating from interstellar polycyclic aromatic hydrocarbons (PAHs) and some warm interstellar dust, both likely unrelated to the progenitor system. Since the progenitor system lies at the edge of the PAH cloud, we use {\tt starbugII} \citep{Nally2023, Nally2024} to re-measure fluxes in the MIRI filters with a more complex diffuse background measurement and subtraction relative to {\tt DOLPHOT}. We also perform injection recovery of point sources in the same extended dust region to validate the photometry, and appropriately scale flux uncertainty based on the background.

We use aperture photometry within {\tt starbugII} and perform aperture corrections using simulated MIRI PSFs with detector distortion effects using {\tt stpsf} \citep{Perrin14}. We choose aperture photometry over forced PSF photometry based on the accuracy of injected source recovery (median flux bias of $-10\%$ versus $-30\%$ across filters). We inject 3--20 point sources at sites chosen to have a diffuse background level within $50\%$ of the progenitor system, at a distance of 20--150 pixels and a separation of at least four times the FWHM from each other. We run a Monte Carlo with 50 realizations of injected sources, independently per filter, and measure the recovered flux using {\tt starbugII} aperture photometry for each source. The injected sources have flux similar to that of the progenitor, and in the detected filters, $94\%$ of the injected sources are recovered at S/N~$\ge 3$ in a representative realization. Since the local background is complex, we measure the recovery fraction per filter ($73$--$96\%$ in detected filters) as a $1/r$ weighted median across all injected sources, where $r$ is the distance from the progenitor system.

We measure the local background around the progenitor system using box sizes ranging from 5--40 pixels across filters, although the measured flux is largely insensitive to this choice ($1$--$17\%$ change in detected filters). A point source produces a flat curve of growth, and extended emission increases flux at larger apertures. We find the curve of growth to rise, typically beyond the $50\%$ encircled energy of the PSF (EE50) in filters redward of $7\,{\rm \mu m}$, with $33$--$57\%$ higher flux at EE70 than EE50 in detected filters. We pick the highest signal-to-noise detection that agrees within $1\sigma$ (PSF flux error) to the smallest aperture (EE30--EE50), and apply aperture corrections using the corresponding encircled energy from the PSF. To estimate the flux uncertainty, we add the site-to-site scatter in injected sources (1.48 $\times$ distance-weighted MAD; $12$--$25\%$ of the flux in detected filters) and the distance-weighted median flux bias ($4$--$38\%$) to the statistical photon noise ($8$--$11\%$) in quadrature.

We report the combined photometry in Tables~\ref{tab:hst} and \ref{tab:jwst}, where the {\it HST} and NIRCam values are from {\tt DOLPHOT} and MIRI values are from {\tt starbugII} with the injection-recovery corrections. The counterpart is the NIRCam source identified using the F150W2 reference image. We mark epochs with combined S/N~$\ge 3$ as detections, where the S/N is calculated from the statistical photon noise alone and does not include the injection-recovery uncertainties. Fainter epochs are $3\sigma$ upper limits from the forced measurement, or from the local {\tt DOLPHOT} sky around neighboring stars when the source itself is consistent with zero flux. While ACS F658N and WFC3 F625W have detections (S/N $\approx 3.9$ and $3.3$), they may include nebular H$\alpha$ from the surrounding arm rather than photospheric light from the progenitor system. Therefore, we treat the {\it HST} photometry as non-detections for the progenitor system and model only the NIR--MIR SED.

\subsection{Alignment between Pre- and Post-Explosion Imaging}
\label{ssec: align}

We aligned the post-explosion \textit{HST}/WFC3 F555W imaging of SN~2026sqf to the pre-explosion \textit{JWST}/ NIRCam F150W2 mosaic using stars detected in both frames. First, we use JHAT to place the individual F555W \texttt{flc} frames onto a common WCS. We then measured a residual translation between the F555W subarray and the F150W2 coadd from $N=18$ isolated stars with well-detected Gaussian centroids on both images. The median shift is $(-20.5,-21.4)$\,mas (HST minus NIRCam), with a clipped residual RMS of $0\farcs014$. By leaving out half of the common alignment sources, we estimate the systematic uncertainty in our alignment solution using star--star residuals and find there is a $\sim$11--16\,mas systematic floor. Combining this term with the empirical multi-frame SN photocenter scatter and the NIRCam centroid uncertainty yields a total relative astrometric uncertainty of 18.6\,mas.

As described above, SN~2026sqf is saturated in every 30\,s F555W exposure. We measured its photocenter with an empirical WFC3 PSF fit to the unsaturated wings (rejecting saturated and bleed pixels), finding $\alpha_{\rm J2000}=10^{\rm h}38^{\rm m}47\fs951$, $\delta_{\rm J2000}=+53^{\circ}30'34\farcs07$ on the native JHAT WCS. The nearest bright point source on the F150W2 image, measured from its {\tt DOLPHOT} centroid, has $\alpha_{\rm J2000}=10^{\rm h}38^{\rm m}47\fs954$, $\delta_{\rm J2000}=+53^{\circ}30'34\farcs08$. After applying the F555W--F150W2 translation, the SN--counterpart offset is $\Delta\alpha=-3.1$\,mas, $\Delta\delta=+13.6$\,mas ($|r|=13.9$\,mas), or $0.75\sigma$ relative to the 18.6\,mas uncertainty. We conclude that the source identified using the F150W2 reference image is astrometrically coincident with SN~2026sqf.

In the {\tt DOLPHOT} catalog constructed on the F150W2 reference frame, applying quality cuts following \citet{Suresh2026}---signal-to-noise $\geq3.5$ (and $>5$ for the chance-coincidence sample), crowding $<2$, $\mathrm{sharpness}^{2}<0.3$, and object type $\leq3$---there are 74 sources within $3''$ of the aligned SN position (81 at ${\rm SNR}\geq3.5$). The nearest quality-cut source coincides with the F150W2 counterpart discussed above. We therefore estimate the probability that an unrelated $>5\sigma$ source would fall within $1\sigma$ of an arbitrary position to be $\sim0.3\%$ and conclude that there is a negligible probability of chance coincidence between SN\,2026sqf and its pre-explosion counterpart.  We are therefore confident that the candidate detected in pre-explosion {\it JWST} imaging is likely associated with SN\,2026sqf and unlikely to have been detected by chance. Hereafter, we refer to this candidate as the progenitor system of SN\,2026sqf.

\subsection{Keck/LRIS Spectroscopy}
\label{sec:lris}

We observed SN\,2026sqf with the Low-Resolution Imaging Spectrograph \citep[LRIS;][]{LRIS} on the Keck~I telescope on 2026 July 16.25 UT (MJD 61237.25; PI Jacobson-Gal{\'a}n).  The D560 dichroic sent the light to the 600/4000 grism on the blue camera and the 1200/7500 grating, centered at 6260~\AA, on the red camera.  The recorded dispersions are 0.63~\AA\ pix$^{-1}$ from 3140 to 5640~\AA\ and 0.41~\AA\ pix$^{-1}$ from the dichroic crossover to 7100~\AA.  The 1.0$''$ long slit was set at a position angle of $93^{\circ}$, within $1^{\circ}$ of the parallactic angle, at airmass 2.13.  We took one 40~s blue exposure and one 60~s red exposure.  Flux calibration used Feige~34, observed at a similar airmass of 2.03.  The blue spectrum was scaled by 1.11 and joined to the red spectrum at 5643~\AA.

We obtained a second LRIS spectrum on 2026 November 5.64 UT (MJD 61349.64; PI Shin, PID C426).  The D560 dichroic again fed the 600/4000 grism, with the 400/8500 grating centered at 7830~\AA\ on the red camera.  The blue camera was binned $2\times2$ and the red camera $2\times1$, giving recorded dispersions of 1.26~\AA\ pix$^{-1}$ from 3140 to 5650~\AA\ and 1.19~\AA\ pix$^{-1}$ from 5420 to 10300~\AA.  The 1.0$''$ long slit was set at a position angle of $150^{\circ}$ at airmass 1.44.  We took two 100~s exposures on each camera.  Flux calibration used G191-B2B, observed at a similar airmass of 1.50.  We reduced our LRIS spectra following standard procedures in {\tt pypeit} and {\tt Lpipe} \citep{pypeit:joss_pub,pypeit:zenodo,Perley19}.  We show both spectra in Figure~\ref{fig:spectrum}.

\section{Spectral Classification of SN\,2026\MakeLowercase{sqf} and Its Line-of-Sight Extinction}
\label{sec:class}

Figure~\ref{fig:spectrum} shows the spectra in the rest frame of the host, NGC\,3310, at $z=0.003312$ \citep{Galbany18}.  The first observation, on 2026 July 16.25 UT (MJD 61237.25), is 8.0~days after the discovery on 2026 July 8.25 UT \citep{Wiggins26} and 9.6~days after the midpoint of the explosion window bounded by the last non-detection at MJD 61226.23 and the first detection at MJD 61229.17 \citep{Wiggins26,Rehemtulla2026}.  We refer to this epoch as $+10$~days.  The second observation, on 2026 November 5.64 UT (MJD 61349.64), is 120.4~days after discovery and 121.9~days after the same explosion midpoint.  We refer to this epoch as $+122$~days.  The upper panel compares both epochs with the Type Ia-CSM SN\,2022erq, at $+13$~days and $+123$~days.  The spectra are scaled to the continuum between 4500 and 5400~\AA\ and offset vertically.  The lower panel is the observed-frame zoom on \ion{Na}{1}~D used for the reddening limit in Section~\ref{sec:naid}.

\subsection{Spectroscopic Classification of SN\,2026sqf}
\label{sec:lines}

\begin{figure}
    \includegraphics[width=\columnwidth]{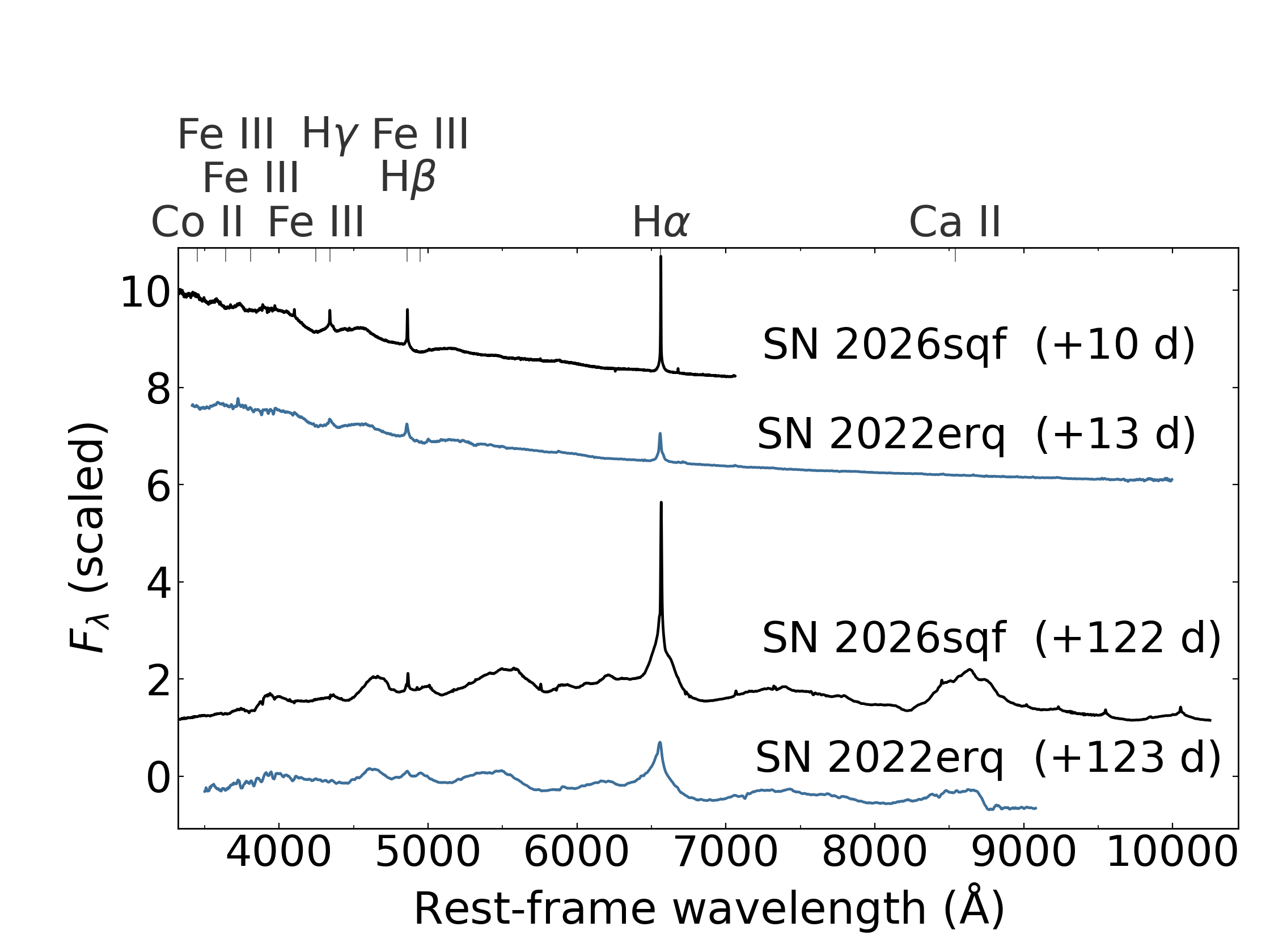}
    \includegraphics[width=\columnwidth]{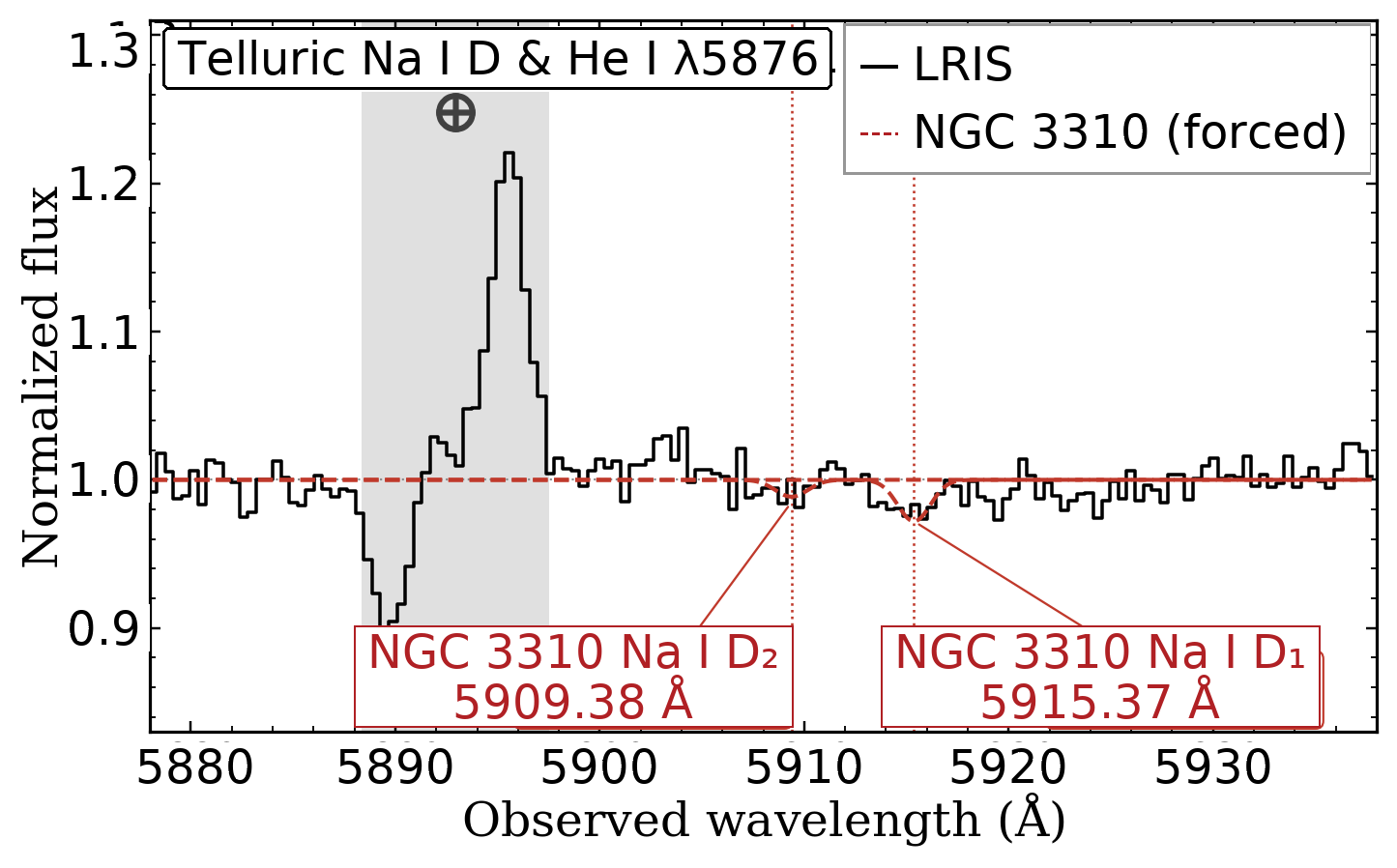}
    \caption{{\it Top}: Rest-frame spectra of SN\,2026sqf and the Type Ia-CSM SN\,2022erq.  The Keck/LRIS spectra of SN\,2026sqf at $+10$~days and $+122$~days are shown in black.  The Lick/Shane Kast spectrum of SN\,2022erq at $+13$~days and the NOT/ALFOSC spectrum at $+123$~days are shown in blue. The spectra are scaled to the continuum between 4500 and 5400~\AA\ and offset vertically.  The marked absorption troughs are \ion{Co}{2} and \ion{Fe}{3}.  H$\gamma$, H$\beta$, and H$\alpha$ are narrow emission lines at the redshift of NGC\,3310, and \ion{Ca}{2} marks the near-infrared triplet.  {\it Bottom}: Continuum-normalized LRIS spectrum around \ion{Na}{1}~D.  The shaded interval is residual telluric \ion{Na}{1}~D and \ion{He}{1} from the SN, and is excluded from the reddening measurement.  The red dashed curve is a doublet forced at the NGC\,3310 wavelengths 5909.38 and 5915.37~\AA.  The host lines are undetected.  The SN\,2022erq spectra were published by \citet{Zhai2026} and retrieved from WISeREP \citep{wiserep}.}\label{fig:spectrum}
\end{figure}

We identify narrow lines of H$\alpha$, H$\beta$, and H$\gamma$ in SN\,2026sqf at the rest velocity of its host galaxy.  A two-component Gaussian fit to H$\alpha$ gives a narrow core with ${\rm FWHM}\approx150$~\kms\ and an intermediate component with ${\rm FWHM}\approx1200$~\kms, similar to Lorentzian profiles in CSM-interacting ``IIn-like" SNe \citep[e.g.,][]{JacobsonGalan2024}, indicating electron scattering in an optically thick CSM. The narrow core is broader than the unresolved instrumental profile, so the line appears resolved at this velocity.

We also label troughs of absorption due to \ion{Co}{2} near 3450~\AA\ and \ion{Fe}{3} near 3640, 3810, 4250, and 4950~\AA.  The \ion{Fe}{3}~$\lambda5129$ minimum is at 4950~\AA, a blueshift of $10{,}500$~\kms, and the \ion{Fe}{3}~$\lambda4404$ minimum is at 4238~\AA, a blueshift of $11{,}300$~\kms.  The bluer \ion{Fe}{3} troughs fall at the same velocity.  Strong \ion{Fe}{3} and \ion{Co}{2} with weak or undetectable \ion{Si}{2} is characteristic of the early-time spectra of SNe Ia-CSM, which resemble the iron-dominated spectra of overluminous SNe\,Ia such as 1991T \citep{Silverman2013}.

In Figure~\ref{fig:spectrum}, we find a strong spectroscopic similarity between a spectrum of SN\,2022erq taken on 2022 March 24 \citep[with redshift of $z=0.066$ removed;][]{Zhai2026} and our LRIS spectrum of SN\,2026sqf at $+10$~days.  The continua agree from \ion{Co}{2} on the blue end through H$\alpha$.  Both objects show the \ion{Fe}{3} troughs, the weak region around the expected \ion{Si}{2}~$\lambda6355$ absorption, and the narrow Balmer emission.  SN\,2022erq was classified from this same combination of Fe, Co, and Balmer features as a SN\,Ia-CSM.

The same agreement continues at late times.  Our LRIS spectrum at $+122$~days extends through the \ion{Ca}{2} near-infrared triplet and beyond 10{,}000~\AA.  Narrow Balmer emission persists, and the spectrum matches the NOT/ALFOSC spectrum of SN\,2022erq at $+123$~days \citep[2022 July 12;][]{Zhai2026} from the blue end of that spectrum through the \ion{Ca}{2} feature near 8500~\AA.  We therefore consider SN\,2026sqf to be a SN\,Ia-CSM similar to findings in \citet{Szalai2026}, with a close spectral match to SN\,2022erq at both epochs.

\subsection{Extinction from \ion{Na}{1}~D}
\label{sec:naid}

The lower panel of Figure~\ref{fig:spectrum} is the continuum-normalized spectrum from 5880 to 5940~\AA.  This measurement constrains the column of interstellar gas in NGC\,3310, which we include below in our modeling of the pre-explosion counterpart.

The shaded complex from 5888 to 5898~\AA\ is residual telluric \ion{Na}{1}~D: an absorption core near 5890~\AA\ and a narrow emission spike near 5895~\AA\ left after the sky subtraction.  Due to the high airmass at the time the LRIS spectrum was observed, we see a significant component of mesospheric sodium absorption as well as the narrow, blended \ion{He}{1} $\lambda$5876 line and ignore this component in our analysis. Instead, we adopt the Milky Way reddening from the \citet{Schlafly11} dust map, $E(B-V)=0.022$~mag, to SN\,2026sqf.

The host Na\,I~D doublet lies at 5909.42 and 5915.45~\AA\ for $z=0.003312$.  We perform a forced fit at these wavelengths as drawn in Figure~\ref{fig:spectrum}, corresponding to air wavelengths at $z=0.0033$ of 5909.38 and 5915.37~\AA.  We fit a Gaussian to each component with the centroids fixed at the host wavelengths and the width fixed to the unresolved instrumental profile, ${\rm FWHM}=1.6$~\AA.  The D$_{2}$ equivalent width is $0.00\pm0.01$~\AA.  A shallow dip at D$_{1}$ has an equivalent width of $0.03\pm0.01$~\AA.  Based on this fit, we adopt a $3\sigma$ limit of ${\rm EW}({\rm D}_{2})<0.04$~\AA.  Following the empirically derived relation between Na\,I~D equivalent width and $E(B-V)$ from \citet{Poznanski12}, we derive a limit of $E(B-V)<0.017$~mag.  Based on the epoch of this spectrum, we infer that exterior to $9\times10^{14}$~cm (estimated shock radius at $+10$\,days assuming $v_{sh}=10^4\,{\rm km/s}$) there is minimal excess extinction in NGC\,3310, although we revisit this constraint in light of dust in the circumstellar environment surrounding SN~2026sqf again in Section~\ref{sec:progenitor}.

\section{The Progenitor System of SN\,2026\MakeLowercase{sqf}}
\label{sec:progenitor}

\begin{figure}
    \includegraphics[width=\columnwidth]{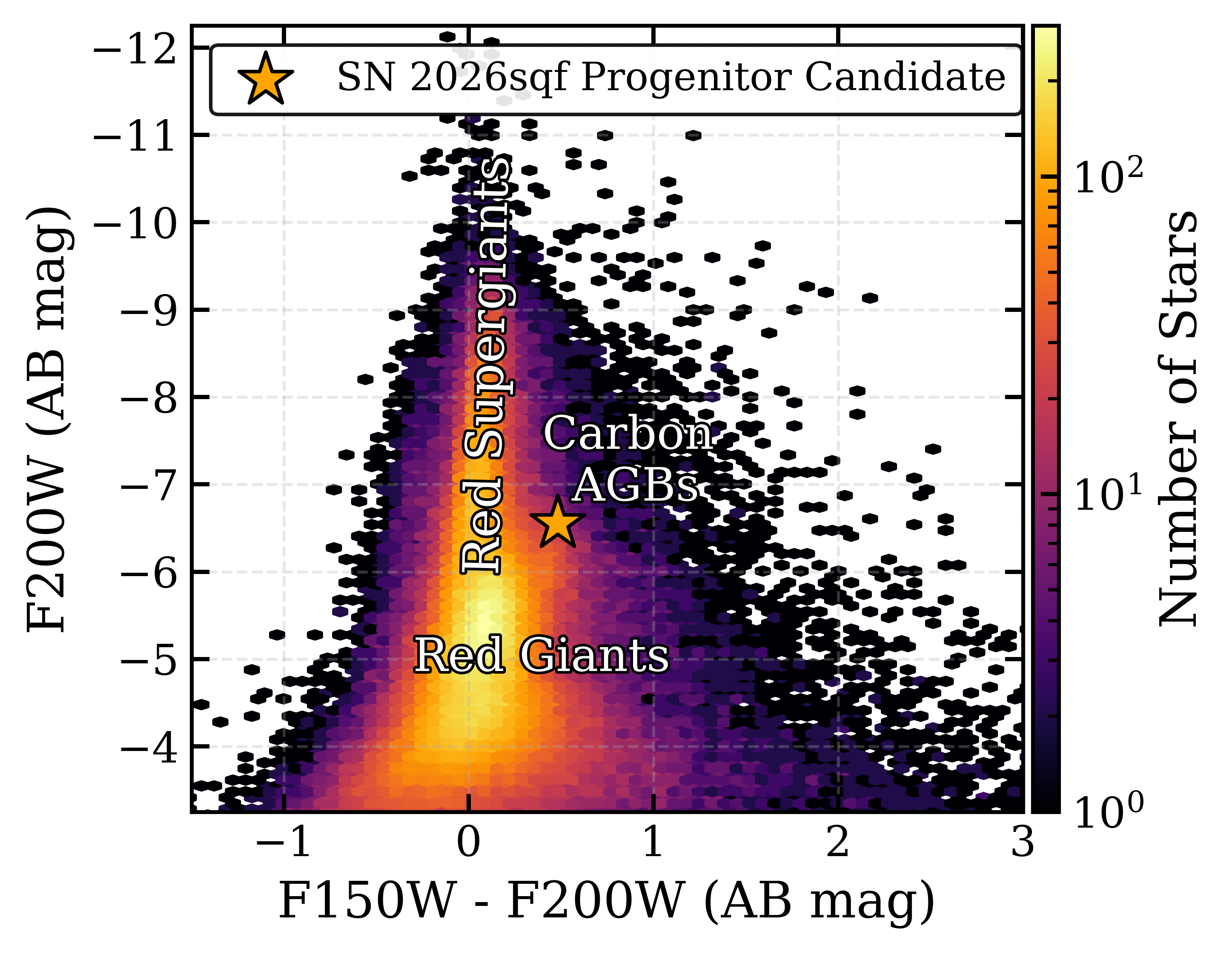}
    \caption{F150W-F200W color magnitude diagram of NGC\,3310 with the SN\,2026sqf progenitor system position marked by a blue star. The progenitor system lies on the carbon AGB branch of the CMD and is distinctly redder than the red supergiant branch, marked as a near-vertical sequence.}\label{fig:cmd}
\end{figure}

\begin{figure}
    \includegraphics[width=\columnwidth]{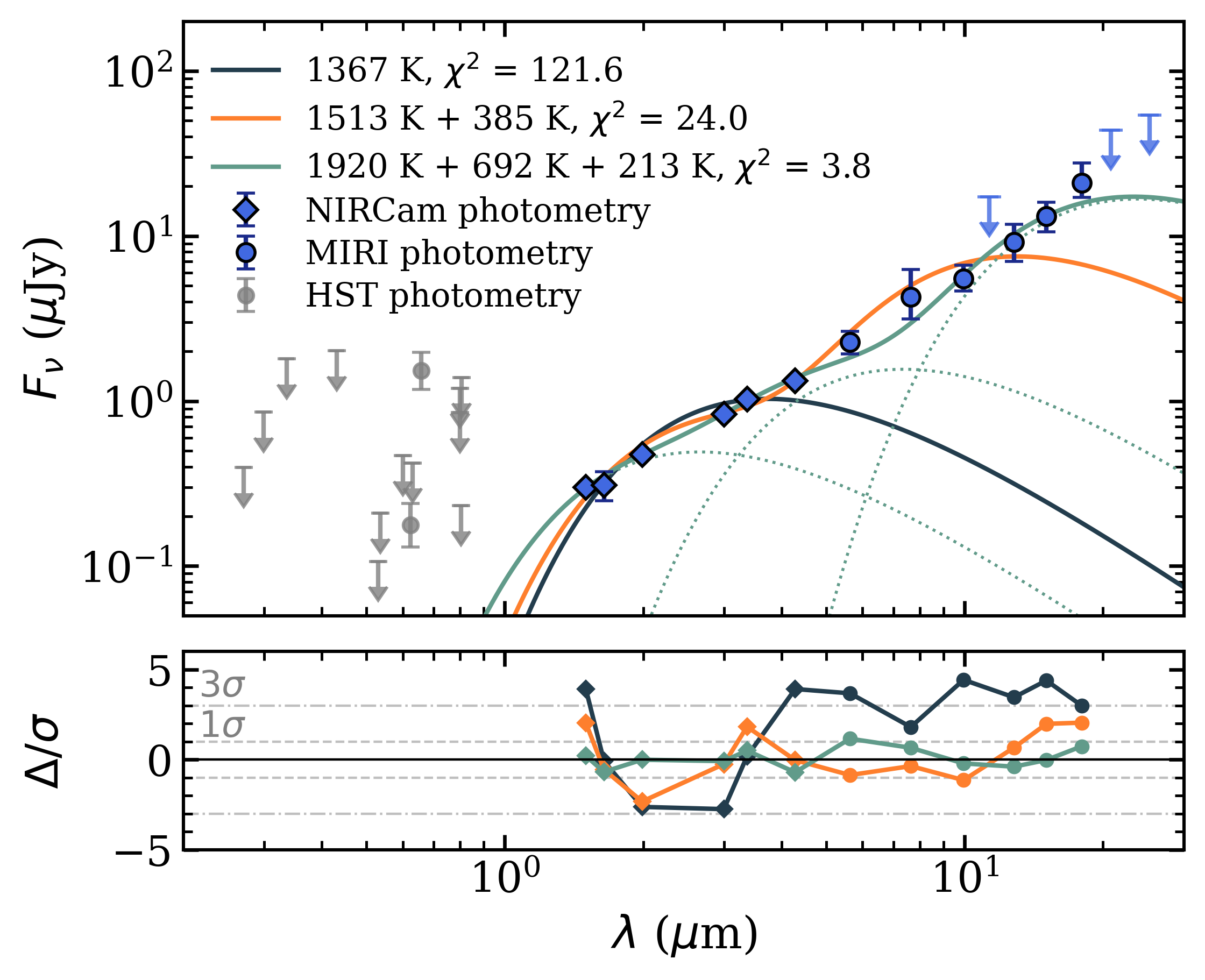}
    \caption{Photometry of the SN\,2026sqf progenitor system, with multi-component blackbody fits to its spectral energy distribution (SED). At least three blackbody components are required to model the full SED ({\it green}): a heavily reprocessed 1{,}920\,K stellar component, 692\,K warm dust, and 213\,K cold dust to fit points redder than 12\,{$\rm\mu m$}, with a total luminosity of $\log(L/L_{\odot})=4.72$. We fit only to the {\it JWST} SED, as {\it HST} recovers only H$\alpha$ flux, which may be unrelated to the progenitor system.}\label{fig:bb}
\end{figure}

We now turn to the SED of the SN\,2026sqf progenitor system and model the dust emission from the stellar system before explosion. Motivated by its location in the F150W--F200W CMD in Figure~\ref{fig:cmd}, the progenitor system lies on the carbon AGB sequence \citep{Boyer11, Boyer2024}. The steeply rising SED places it with extreme AGBs \citep[estimated to be $\lesssim6\%$ of the AGB population;][]{Boyer2015, Thomson2009, Khan2010}, which have large dust masses in their circumstellar environments. A blackbody fit to the SED requires at least three components, with an extinguished photosphere, warm and cool dust to reproduce the 15--18$\,{\rm \mu m}$ flux (Figure \ref{fig:bb}). We explore physically motivated dust radiative transfer modeling of the star in this section. Due to non-detections in {\it HST} (except H$\alpha$), we focus only on the 1.5--25\,${\rm \mu m}$ NIRCam and MIRI photometry, and explore the ionized hydrogen flux in Section \ref{ssec: halpha}. Since our NIR and MIR data are separated by 1.93\,yr, we explore the time evolution of the progenitor system between these epochs in Section \ref{ssec: variability}.

\subsection{Radiative Transfer Modeling of the Counterpart SED}

We model the SED as a central stellar source irradiating spherically symmetric circumstellar dust shells, using the 1D radiative transfer code {\tt DUSTY} \citep{Ivezic97, Ivezic1999}. We follow a modeling setup similar to \citet{Suresh2026}, fitting for the stellar effective temperature, inner dust temperature, luminosity, and dust optical depth. The steeply rising ($F_{\nu} \propto \nu^{-1.8}$) MIR SED implies a significant cold dust component surrounding the progenitor system. Such dust-enshrouded objects are rare among RSGs \citep{Beasor22} and make up only a few percent of AGB stars \citep{Boyer2015}. To allow flexibility in modeling this SED, we also fit for the powerlaw exponent of the dust density profile $\rho \propto r^{-s}$, (usually fixed to a $\rho \propto r^{-2}$ wind for stellar modeling) and shell thickness ($\Delta R/R$), and consider multiple dust shells motivated by the blackbody fit (Figure \ref{fig:bb}).

We test both carbon-rich and silicate-rich dust compositions for fitting the SED, corresponding to C- and M-stars, respectively. We use the MARCS stellar atmosphere models \citep{Gustafsson08} as the central dust heating source for both dust compositions, with $M = 1\,M_{\odot}$, and $\log(g)=0$. We note that the SED fitting results are largely insensitive to the choice of $M$ and $\log(g)$, as these only set the continuum of the input SED at a particular $T_{\rm eff}$ (see Appendix B of \citet{Suresh2026} for a more detailed discussion). Literature studies indicate sub-Solar metallicity ($12+\rm{\log(O/H)}\sim8.2$--$8.4$; \citealt{MirallesCaballero2014}) H\,\textsc{ii} regions and spiral arms in NGC\,3310 \citep{Wehner2006, Smith1996}. Therefore, we use the ${\rm [Fe/H]}=-0.5$ grids for the MARCS models. We also verify that the differences in the SED between using COMARCS models \citep{Aringer2009}, which are more appropriate for C-stars, and MARCS models are minimal ($\lesssim3\%$ change in flux). We use the MARCS grid due to its wider temperature grid range. We extrapolate the Rayleigh-Jeans tail ($\gtrsim 20\,{\rm \mu m}$) using a blackbody if synthetic spectra are unavailable at those wavelengths, and flux-average the full input spectrum at {\tt DUSTY} wavelengths from $10\,$\AA--$3.6\,{\rm cm}$.

We construct regular grids of {\tt DUSTY} SEDs for each dust composition. We consider $T_{\rm eff}$ for the central source from 2600--5250\,K in steps of $200\,{\rm K}$. Motivated by the high blackbody luminosity of the progenitor system, we adopt a super-AGB-like dust composition for the M-star grid, with $85\%$ warm astronomical silicates \citep{Ossenkopf1992} and $15\%\,{\rm Al_{2}O_3}$ by mass. We note that the fit does not strictly require corundum, and only shows a weak preference for it. For C-stars, we adopt $100\%$ amorphous carbon by mass.

We follow a KMH exponential grain size distribution \citep{Sang-Hee1994} with $a_0=0.005\,{\rm \mu m}$, $a_{\rm max} = 0.2\,{\rm \mu m}$ and power-law profile $q=3.5$. This is similar to the grain sizes adopted by the GRAMS C-star and M-star grids \citep{Srinivasan2011}. We test multiple distributions and find that the data prefer smaller grain sizes $(\lesssim 0.3\,{\rm \mu m})$ for either composition, but cannot distinguish standard MRN-like distributions from KMH \citep{Mathis1977}. 

\begin{figure*}[tp]
\centering
\includegraphics[width=\textwidth]{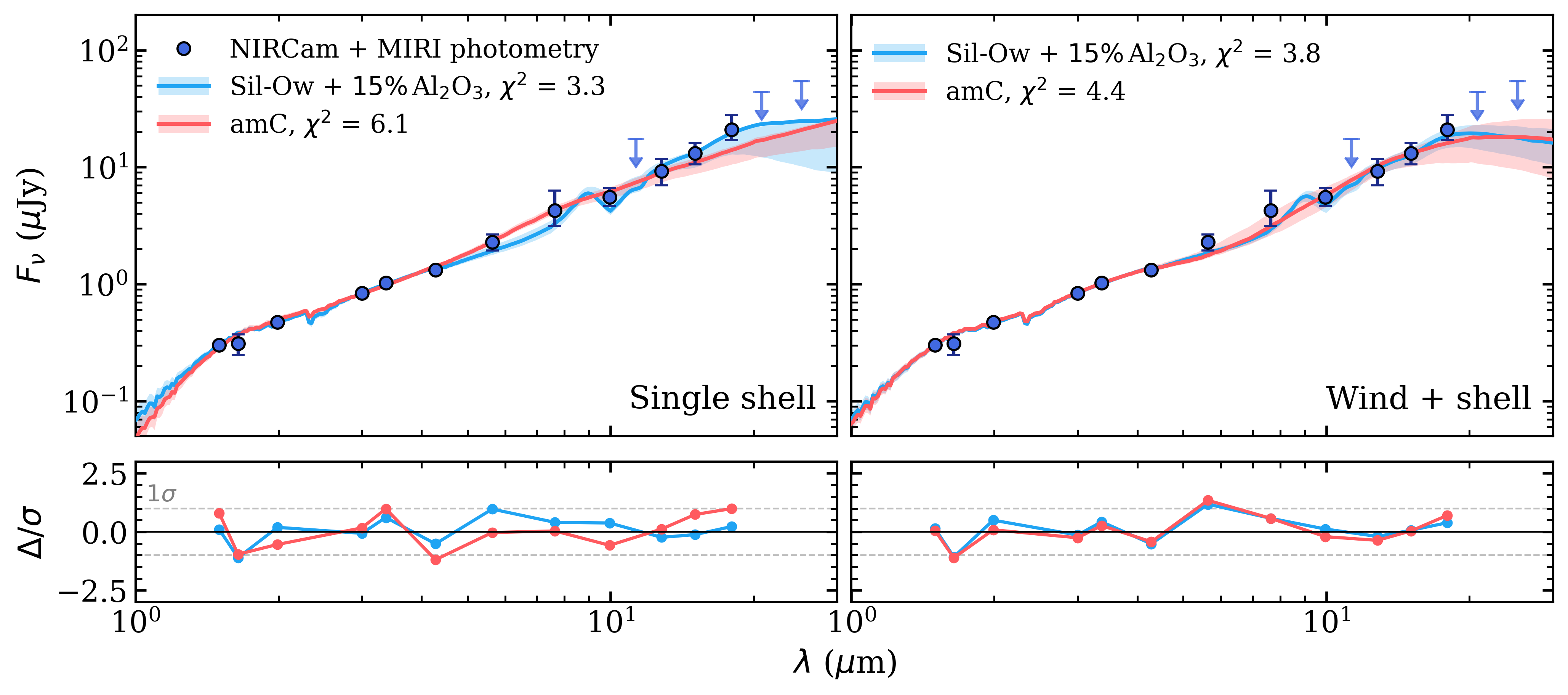}
% \hfill
% \includegraphics[width=0.49\textwidth]{figures/two_shell_fit.png}
\caption{Left: Single dust shell fits to the progenitor system SED. Silicate-rich dust fits the SED slightly better than Carbon-rich dust $(\Delta{\rm ln\,Z}=1.8)$. Both models require a high $T_{\rm eff}$ of $\sim4{,}500\,{\rm K}$, bolometric luminosity around $\log(L/L_{\odot})\sim4.7$, and prefer shallow density profiles, with the best-fit value around $\rho\propto r^{-1.3}$ for silicates and $\rho \propto r^{-0.5}$ for carbon, indicating a declining mass loss history in the last $\sim10$--$1000\,{\rm yr}$. Right: Steady inner wind surrounded by an extended dust shell (both following a $\rho \propto r^{-2}$ density profile) describes the SED equally well, with both compositions fitting about equally. Physically, this implies new warm dust forming around the progenitor system following some earlier mass loss (e.g., CE ejection or variable AGB mass loss). \label{fig:fits}}
\end{figure*}

We sample dust temperature from 150--1500\,K, dust optical depth in the $V$-band from $\tau_{V}=0.1$--100, power-law of the dust density profile from 0.25--2.5, and shell thickness from 1.5--$10^4$. We construct the regular grid at the same grid points for the above parameters for both the C- and M-star grids, with the only difference being $T_{\rm eff}$ and dust composition. We generate SEDs on off-grid points using piecewise cubic Hermite interpolating polynomials (PCHIP), accurate to $\lesssim1\%$ in flux when compared to a full {\tt DUSTY} calculation. We adopt $5\%$ flux conservation accuracy in {\tt DUSTY} and therefore add a $5\%$ uncertainty floor to the model fluxes. For each dust model, we perform parameter inference using {\tt dynesty} \citep{Speagle2020}, following a uniform prior for all parameters except $\tau_V$, which follows a truncated exponential prior. We optimize the likelihood function:

\begin{equation}
\begin{split}
    \ln\mathcal{L}(\theta) = &-\frac{1}{2}\sum_{i,{\rm det}}\left(\frac{\left(f_{i,{\rm obs}} - f_{i,{\rm model}}(\theta)\right)^2}{\sigma_i^2} + \ln\left(2\pi\sigma_i^2\right)\right) \\
    &+ \sum_{i,{\rm lim}}\ln\left(\frac{1}{\sqrt{2\pi}}\int_{-\infty}^{\frac{f_{i,{\rm lim}} - f_{i,{\rm model}}(\theta)}{\sigma_i}}e^{-t^2/2}\,dt\right)
\end{split}
\end{equation}

\noindent where $f_{i, {\rm obs}}$ is the observed flux in $\mu$Jy, $f_{i, {\rm lim}}$ is a $3\sigma$ flux upper limit in $\mu$Jy and $\sigma_i$ is the corresponding uncertainty. The second term is the area under the Gaussian cumulative distribution function for non-detections. We correct the photometry for Milky Way extinction using the SFD dust map \citep{Schlafly11} following the \citet{Gordon2023} relation, and assume zero host extinction ($E(B-V)\lesssim0.02$; Section \ref{sec:naid}). 

\begin{figure*}
    \includegraphics[width=\textwidth]{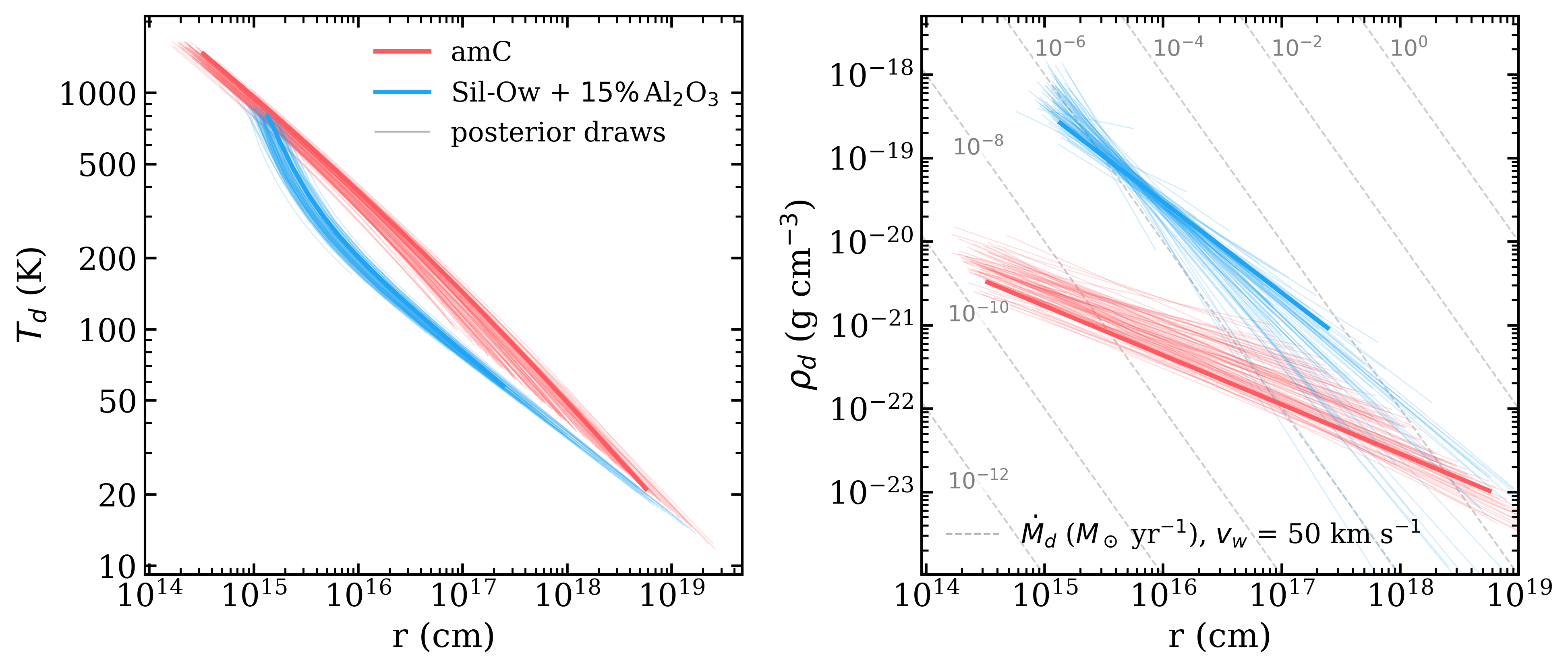}
    \caption{Inner dust temperature and dust shell density profile for the single shell model with silicate-rich (\textit{blue}) or carbon-rich (\textit{red}) dust. We show 100 randomly sampled posterior draws for readability and lines of constant dust mass-loss rate as dashed lines. The shell prefers a shallow density profile of $\rho \propto r^{-1.3}$, indicating a declining dust mass loss rate, with $\sim10^{-6}\,{M_{\odot}\,{\rm yr}^{-1}}$ at present day from $\sim10^{-4}\,{M_{\odot}\,{\rm yr}^{-1}}$ at a lookback time of $\sim1000\,{\rm yr}$\label{fig:single_shell_structure}}
\end{figure*}

We find the silicate-rich dust model to fit the observed SED slightly better than the carbon-rich model (Figure \ref{fig:fits}), with $\Delta\ln Z=1.8$ when comparing across the same prior volume. We note that this preference is not statistically significant, and the pre-existing dust surrounding SN\,2026sqf could plausibly be carbon-rich too. We summarize the inferred $T_{\rm eff}$, $\log(L/L_{\odot})$, $\tau_V$, and radial extent, density profile, and dust mass in the dust shells for both dust compositions for the single-shell models in Table \ref{tab:dusty_fits} and show the posterior distributions in Figure \ref{fig:corner}. For both dust compositions, we require a hot ($T_{\rm eff}\sim4500$--$4700\,{\rm K}$), luminous ($\log(L/L_{\odot})\sim4.7$--$4.8$) central source heating the dust. In either case, the inferred temperature and luminosity are anomalous for a single AGB star, which is generally cool ($T_{\rm eff}\sim2500$--$3500\,{\rm K}$) and has its luminosity limited to $\log(L/L_{\odot})\lesssim 4.7$ by the core-mass–luminosity relation and the Chandrasekhar limit \citep{Herwig05, Groenewegen2009}. Instead, it is similar to a hot red supergiant \citep{Davies13, Suresh2026} or a cool yellow supergiant \citep{Drout2009}. While its luminosity is plausibly consistent with a super-AGB star, such stars are generally expected to be found at cooler temperatures \citep{Botticella2009, OGrady2020}. Regardless of the dust composition, we find a hot, luminous, relatively compact ($R_{\rm BB}\sim400\,{R_{\odot}}$ from the inferred $T_{\rm eff}$ and $L$) central source (Table \ref{tab:dusty_fits}). 

We also find that the data prefer a shallow dust density profile with $s=1.29_{-0.26}^{+0.32}$ for silicates or $s=0.55_{-0.11}^{+0.09}$ for carbon, implying that most of the pre-explosion dust in the system is located at a large distance ($90\%$ of dust warmer than 100\,K beyond $\gtrsim10^{16}\rm cm$) from the progenitor system. We discuss the robustness of this measurement due to uncertainties in dust composition in Appendix \ref{appendix:caveats}, and Figure \ref{fig:grains}, and conclude that the shallow profile is strongly preferred for carbon dust, and is only weakly favored for silicate dust. We assume a constant outflow velocity of $v=50\,{\rm km\,s^{-1}}$, supported by the narrow line emission profiles in early-time spectra (FWHM of narrow \ion{He}{1} $\lesssim50\,{\rm km}\,{\rm s}^{-1}$; Section \ref{sec:lines}). The dust mass-loss rate would then be $\dot{M_d} = 4\pi r^2 v_w \rho(r) \propto r^{2-s}$, implying that the progenitor system needs to have a declining dust mass-loss history in the last $\sim10$-$400$ years before explosion (Figure \ref{fig:single_shell_structure}). This is similar to the single-shell CSM fit for SN\,2018evt, which had a shallow density profile with $s=1.15$, as well as the flat density profile inferred for SN\,2002ic and SN\,2005gj \citep{Wang2024, Chugai2004, Chugai2004b, Aldering06}. However, this is in contrast to the superluminous Ia-CSM SN\,2022erq with increasing ($s=3.66$), extreme mass loss ($0.04$--$0.6\,{M_{\odot}\,{\rm yr}^{-1}}$) resulting in dense CSM ($\rho\sim10^{-16}\,{\rm g\,{cm}^{-3}}$ at $r\sim10^{16}\,{\rm cm}$) before explosion \citep{Zhai2026}. The SN Ia-CSM progenitor systems therefore exhibit a diversity in their mass loss histories, similar to results found in SNe IIn analyses \citep{Moriya2014, Ransome2025}.

\subsection{Two-Shell CSM Model}

SNe Ia-CSM show complex CSM geometry, as traced by their interaction powered lightcurves and spectra \citep{Sharma2023, Hiramatsu2026arXiv261114620H}. PTF\,11kx interacted with multiple CSM shells starting $\sim59$\,d after explosion \citep{Dilday2012}, and the mid-IR emission of SN\,2018evt requires dust concentrated at large radii, possibly in two shells separated by a low-density gap, with significant asymmetries \citep{Yang2023, Wang2024}. Delayed interaction with detached CSM shells has also been found in otherwise normal SNe Ia \citep{Graham2019, Mo2025} and in stripped-envelope SNe such as SN\,2014C and SN\,2019yvr \citep{Milisavljevic2015, Margutti2017, Ferrari2024, Kilpatrick2021}. 

\begin{figure*}
    \includegraphics[width=\textwidth]{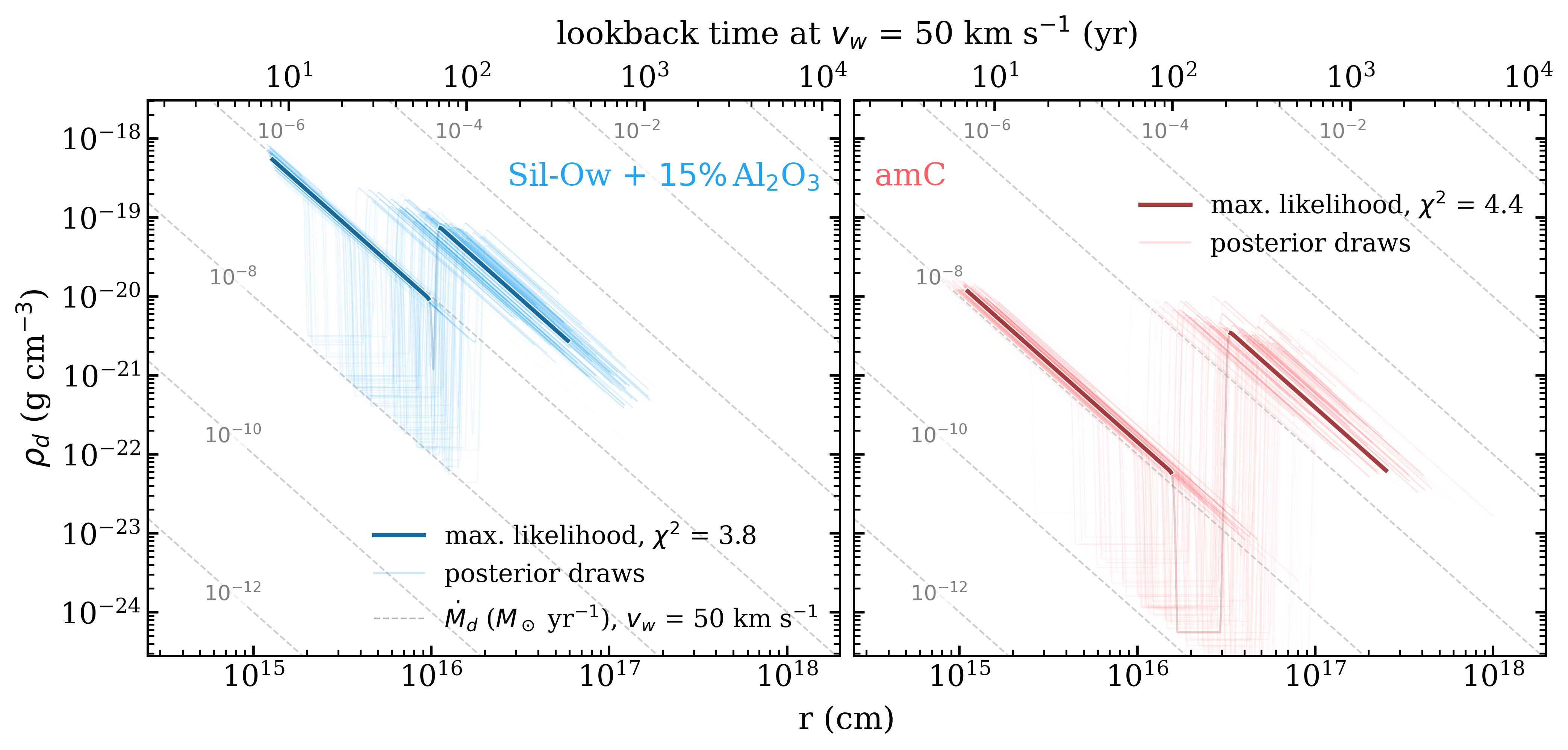}
    \caption{Dust shell density profile in the steady wind and detached shell scenario. We show 100 randomly sampled posterior draws for readability. A steady wind dust shell around the progenitor system requires a density spike by a factor of 10--100 at $\sim10^{16}\,{\rm cm}$. Assuming an AGB wind velocity of $50\,{\rm km\,s^{-1}}$, this requires an 1--2 orders-of-magnitude drop in the dust mass-loss rate $\sim70$--$200$ years ago. We emphasize that the specific structure of the gap density is arbitrary, and only interpret the system using the dust mass-loss rates and densities of the wind and shell. \label{fig:two_shell_structure}}
\end{figure*}

Motivated by the presence of such shells, we test a similar geometry where an inner dusty wind within a detached CSM shell surrounds the progenitor system. We model these components as steady winds, following a $\rho \propto r^{-2}$ density profile. We compute an analytic normalized density profile $\eta(y)$ as

\begin{equation}
    \eta(y) =
    \begin{cases}
    \dfrac{f_{\rm w}}{y^2}\,\dfrac{R_{\rm wind}}{R_{\rm wind}-R_{\rm in}}, & {\scriptstyle R_{\rm in}\le r\le R_{\rm wind}} \quad \\[2ex]
    {\rm max}\left[0.01*\eta(R_{\rm wind}), 10^{-11}\right], & {\scriptstyle R_{\rm wind}<r<R_{\rm shell}} \quad \\[1ex]
    \dfrac{(1-f_{\rm w})}{y^2}\,\dfrac{R_{\rm shell}}{R_{\rm in}}\,\dfrac{\,R_{\rm out}}{(R_{\rm out}-R_{\rm shell})}, & {\scriptstyle R_{\rm shell}\le r\le R_{\rm out}} \quad 
    \end{cases}
\label{eq: etay}
\end{equation}

where the components represent a wind extending from $R_{\rm in}$ to $R_{\rm wind}$, followed by a gap, and a detached shell extending from $R_{\rm shell}$ to $R_{\rm out}$, respectively, with $y=r/R_{\rm in}$. $f_{\rm w} = \tau_{\rm wind}/\tau_V$ is the fraction of the optical depth in the wind, and $\eta$ is normalized such that $\int_1^{R_{\rm out}/R_{\rm in}}\eta\,dy = 1$. The density profile in physical units is then given by $\rho(y) = \tau_V{\eta(y)}/{\kappa_VR_{in}}$. Since $\tau_V\propto\int\rho dr$, the dust optical depth can be analytically calculated for the inner and outer shells, and summed to obtain the total $\tau_V$. By construction, the wind and shell can be described by distinct, constant dust mass-loss rates (see Figure \ref{fig:two_shell_structure} for a visual representation of the density profile in Equation \ref{eq: etay}). The wind can have a higher or lower dust mass-loss rate than the shell, and the density profile does not enforce a particular ordering. Based on the single-shell results, we fix $T_{\rm eff} = 4500\,{\rm K}$ and $T_{\rm in} = 790\,{\rm K}$ for the silicate model, and $T_{\rm eff} = 4670\,{\rm K}$ for carbon. We also fit for $T_{\rm in}$ for the carbon model since it is not well constrained by the single-shell fit, unlike for silicates (Table \ref{tab:dusty_fits}).

Similar to the single-shell case, we compute a regular grid of SEDs using {\tt DUSTY} across the new parameters. We set the density in the gap between the shells to $1\%$ of the value at the wind edge and set the minimum value of $\eta$ to $10^{-11}$, to avoid numerical issues within {\tt DUSTY}. For similar numerical reasons, we use a logistic function with steepness $k=100$ to model sharp density changes around the gap. As before, we use PCHIP interpolation at off-grid points, staying within $1\%$ of the {\tt DUSTY} SEDs. We fit the SED using nested sampling and infer the posteriors. We note that the specific density profile of the gap is arbitrary, and only interpret the dust density profile we infer for the wind and outer shell (Figure \ref{fig:two_shell_structure}).

While we find better evidence for the wind+shell model for both dust compositions, this likely reflects the smaller prior volume due to the fixed parameters. Based on $\chi^2$, both the single-shell and wind+shell models fit the SED roughly equally. As with the single shell, the outer edge of the detached shell is unconstrained because we lack the deep MIR or longer-wavelength data needed. Hence, we restrict the outer edge to a maximum value of $8\times10^{17}\,{\rm cm}$, beyond which the SED is no longer sensitive to the cold dust. This fixed outer radius also caps the total dust mass, depending on the density profile and dust temperature profile.

The bolometric luminosity, total dust optical depth along the line of sight, and warm dust mass for the wind+shell model are similar to single-shell model values (Table \ref{tab:dusty_fits}). Both the single-shell and wind+shell models prefer a fall in the dust mass-loss rate, despite this feature not being forced, and a luminous central source that heats the dust. We show the density profile and dust mass-loss history of the progenitor system assuming the steady wind and detached shell scenario in Figure~\ref{fig:two_shell_structure}. For the assumed silicate dust composition, this model requires a drop in the dust mass-loss rate from $\sim10^{-5}\,{\rm M_{\odot}\,{\rm yr^{-1}}}$ to $\sim10^{-6}\,{\rm M_{\odot}\,{\rm yr^{-1}}}$ $\sim60$ years ago. However, if the progenitor system can support a $50\%$ alumina fraction, the drop is not strictly required (Appendix \ref{appendix:caveats}), but is weakly favored. For carbon-rich dust, the density dip occurs at $3\times10^{16}\,{\rm cm}$, resulting from a more drastic change in the dust mass-loss rate, from $\sim10^{-6}\,M_{\odot}\,{\rm yr^{-1}}$ to $\sim10^{-8}\,M_{\odot}\,{\rm yr^{-1}}$ $\sim200$ years ago. While this could result from a new outflow catching up to a pre-existing shell, we also find a gap of $0.4$--$1.5\times10^{16}\,{\rm cm}$ might be needed between the shells. The near-abrupt drop for silicate models is difficult to explain using standard binary mass-loss mechanisms, while detached shells like the carbon model fit prefers have been observed in SNe Ia-CSM and evolved field AGB stars \citep{Dilday2012, Jura1994}.

\begin{deluxetable*}{lcccc}
\tablecaption{Inferred dust parameters of the SN\,2026sqf progenitor system\label{tab:dusty_fits}}
\tablehead{
\colhead{Parameter} & \colhead{amC single-shell} & \colhead{Sil-Ow+${\rm Al_{2}O_3}$ single-shell} & \colhead{amC wind+shell} & \colhead{Sil-Ow+${\rm Al_{2}O_3}$ wind+shell}
}
\startdata
$T_{\rm eff}$ (K) & $4677^{+212}_{-278}$ & $4477^{+326}_{-296}$ & 4670 (fixed) & 4500 (fixed) \\
$T_{\rm in}$ (K) & $1294^{+231}_{-243}$ & $787^{+68}_{-56}$ & $855^{+78}_{-70}$ & 790 (fixed) \\
$\tau_V$ & $9.22^{+1.14}_{-1.30}$ & $18.44^{+2.41}_{-2.33}$ & $7.85^{+0.87}_{-0.88}$ & $17.24^{+1.39}_{-1.46}$ \\
$\log (L/L_\odot)$ & $4.80^{+0.104}_{-0.106}$ & $4.72^{+0.097}_{-0.088}$ & $4.70^{+0.075}_{-0.065}$ & $4.70^{+0.051}_{-0.047}$ \\
$s$ & $0.55^{+0.09}_{-0.11}$ & $1.29^{+0.32}_{-0.26}$ & 2 (fixed) & 2 (fixed) \\
$f_{\rm wind}$ & \nodata & \nodata & $0.114^{+0.029}_{-0.025}$ & $0.389^{+0.130}_{-0.095}$ \\
$R_{\rm in}$ ($10^{15}$\,cm) & $0.39^{+0.33}_{-0.14}$ & $1.26^{+0.30}_{-0.25}$ & $1.10^{+0.37}_{-0.27}$ & $1.28^{+0.05}_{-0.04}$ \\
$R_{\rm wind}$ ($10^{16}$\,cm) & \nodata & \nodata & $1.53^{+1.53}_{-0.78}$ & $0.52^{+0.40}_{-0.23}$ \\
$R_{\rm shell}$ ($10^{16}$\,cm) & \nodata & \nodata & $2.99^{+2.29}_{-1.30}$ & $0.98^{+0.51}_{-0.35}$ \\
$R_{\rm out}$ ($10^{17}$\,cm) & $13.7^{+52.6}_{-11.0}$ & $2.9^{+25.5}_{-2.5}$ & $1.20^{+1.45}_{-0.63}$ & $0.60^{+0.54}_{-0.28}$ \\
$M_d(T_d>100\,{\rm K};\,10^{-3}\,M_\odot)$ & $1.7^{+0.4}_{-0.4}$ & $1.6^{+1.2}_{-0.9}$ & $1.6^{+1.4}_{-1.0}$ & $1.9^{+1.3}_{-1.0}$ \\
\enddata
\tablecomments{Reported parameters are nested sampling posterior medians, with $1\sigma$ errors from the $16^{\rm th}$ and $84^{\rm th}$ percentiles. Here, $T_{\rm eff}$ and $\log(L/L_{\odot})$ are the effective temperature and bolometric luminosity of the central, dust-heating source. $T_{\rm in}$ is the dust temperature at the inner dust edge, $\tau_V$ is the dust optical depth and $s$ is the dust density profile powerlaw exponent ($\rho \propto r^{-s}$). The single shell model is a $\rho\propto r^{-s}$ dust shell with optical depth $\tau_V$ extending from $R_{\rm in}$ to $R_{\rm out}$. The wind+shell model consists of an inner $\rho\propto r^{-2}$ wind with optical depth $f_{\rm wind}\tau_V$ from $R_{\rm in}$ to $R_{\rm wind}$, an empty gap, and a detached $\rho\propto r^{-2}$ shell with optical depth $(1-f_{\rm wind})\tau_V$ from $R_{\rm shell}$ to $R_{\rm out}$. $R_{\rm in}$ is set by $T_{\rm in}$ and $L$. $R_{\rm out}$ is poorly constrained by the SED; its upper range is set by the limits of the model grid. Correspondingly, we only report the warm dust mass $M_d(T_d > 100\,{\rm K})$.}
\end{deluxetable*}

\subsection{Variability and Time Evolution}
\label{ssec: variability}

AGB stars and CE systems resulting from WD-AGB evolution are highly variable \citep{Whitelock2008, Ivanova2013, Clayton2017, Grondin2026}. We use the two epochs of {\it JWST} observations (MIRI in 2024 April and NIRCam in 2026 March, separated by 1.93\,yr) to constrain how variable the progenitor system could have been. Since the two epochs do not share a filter, we fit the NIRCam and MIRI epochs with independent parameter sets, $\theta_{\rm N}$ and $\theta_{\rm M}$, following the likelihood function:

\begin{equation}
\begin{split}
\log\mathcal{L}_{\rm var}(\theta_{\rm N}, \theta_{\rm M}) =\, &\log\mathcal{L}_{\rm NIRCam}(\theta_{\rm N}) + \log\mathcal{L}_{\rm MIRI}(\theta_{\rm M})\\
&- \frac{1}{2}\sum_{{\rm MIRI}} \left[\frac{\ln\left(F_i / F_i(\theta_{\rm N})\right)}{\lambda}\right]^2 \\
&- \frac{1}{2}\sum_{{\rm NIRCam}} \left[\frac{\ln\left(F_j / F_j(\theta_{\rm M})\right)}{\lambda}\right]^2
\end{split}
\end{equation}

\noindent where $\log\mathcal{L}_{\rm NIRCam}$ and $\log\mathcal{L}_{\rm MIRI}$ are the likelihoods calculated using Equation 1, but with only the NIRCam and MIRI data, respectively. The last two terms compare each epoch's model with the other epoch's photometry. Here $\lambda$ is the allowed deviation in $\ln F_\nu$ (i.e., $\approx\lambda$\,mag), which controls the extent of variability between the epochs. For $\lambda = 0.2$, $0.3$ and $0.5$, the change in bolometric luminosity from the MIRI to the NIRCam epoch is $\Delta\log L = 0.08^{+0.11}_{-0.12}$, $0.05^{+0.14}_{-0.13}$ and $0.01^{+0.14}_{-0.13}$\,dex, respectively. While no variability is required, the 95\% intervals allow $|\Delta\log L| \lesssim 0.3$\,dex ($\lesssim0.8$\,mag), which is within the expected range for normal Mira-like pulsations ($\sim1\,{\rm mag}$; \citealt{Whitelock2000}). These widths are comparable to the $\pm0.12$\,dex obtained when each epoch's model is instead required to fit the full SED ($\lambda\sim0$). While the NIRCam epoch tightly constrains the temperature to $T_{\rm eff} = 4550\pm300\,{\rm K}$, an independent MIRI fit returns nearly the full prior range ($2600$--$5000\,{\rm K}$). Therefore, the change in $T_{\rm eff}$ is unconstrained.

We provide the caveat that we only analyze two epochs of data, and therefore the constraints on pulsational variability are weak. The phases of these observations can be similar enough (e.g., 0.25--2\,yr periods for a pulsating CE system; \citealt{Cui2022b}); the data may not require significant variability between the two {\it JWST} epochs while still allowing larger amplitude pulsations.

We also test whether a uniformly moving dust shell between the MIRI and NIRCam epochs affects the SED. We test this under two cases: (1) new dust does not form between the two epochs, and the shell moves outward at $50\,{\rm km\,s^{-1}}$ with its dust mass conserved, and (2) the inner dust shell radius is fixed to the MIRI epoch, while the outer shell keeps expanding. In the first case, the best fit cools the inner edge from 790 to 710\,K and dims the 3--6\,$\mu$m bands by 0.15--0.22\,mag. The fit then prefers a smaller, hotter shell at the MIRI epoch ($R_{\rm in} \sim 7.5\times10^{14}$\,cm, $T_{\rm in} = 940^{+200}_{-155}$\,K), which shifts to $R_{\rm in} \sim 1.0\times10^{15}$\,cm and $T_{\rm in} = 840\pm80$\,K at the NIRCam epoch, close to the combined SED fit solution ($R_{\rm in} \sim 1.3\times10^{15}$\,cm, $T_{\rm in} \sim 790$\,K). In the second case, the outer edge ($\sim 2.3\times10^{17}$\,cm) grows by $\lesssim1\%$, the band fluxes change by $<0.5\%$, and the inferred parameters are unaffected. Neither case is preferred over a static shell, and both give $\Delta\log L$ consistent with zero ($-0.08\pm0.08$ and $-0.10\pm0.08$\,dex).

\subsection{Ionized Hydrogen Surrounding the Progenitor Candidate}
\label{ssec: halpha}

The progenitor system position hosts compact, unresolved hydrogen line emission, detected as H$\alpha$ in {\it HST} F658N in 2003, and as Pa$\alpha$ in {\it JWST}/NIRCam F187N in 2026 (Tables \ref{tab:hst} and \ref{tab:jwst}). The Pa$\alpha$ excess over a smooth subtracted continuum is $6\sigma$, while Br$\alpha$ in F405N is marginal ($\sim3\sigma$). We measure $F({\rm H}\alpha) \approx 6\times10^{-17}\,{\rm erg\,s^{-1}\,cm^{-2}}$ and $F({\rm Pa}\alpha) \approx 6\times10^{-18}\,{\rm erg\,s^{-1}\,cm^{-2}}$, corrected for foreground extinction and, for H$\alpha$, assuming [\ion{N}{2}]/H$\alpha$ $= 0$--$0.4$. For case B recombination at $T_e = 10^4$\,K and $n_e = 10^4\,{\rm cm^{-3}}$ \citep{Hummer1987}, we obtain $Q_{\rm H} = 1.7^{+0.6}_{-0.5}\times10^{48}$ and $(1.5\pm0.2)\times10^{48}\,{\rm s^{-1}}$, respectively. These are lower limits if ionizing photons escape or are absorbed by dust. The two rates are consistent with a constant source over the 23 years between the {\it HST} and {\it JWST} epochs. The line fluxes do not constrain the temperature of the ionizing source, but a blackbody would require $L \gtrsim 2\times10^4\,L_{\odot}$, with the minimum at $T \approx 7\times10^4$\,K. This is consistent with a white dwarf steadily burning hydrogen, although a neighboring late-O star cannot be ruled out.

If the emission was constant, H$\alpha$/Pa$\alpha$ $= 9.8^{+4.1}_{-3.0}$ agrees with the unreddened case B value of 8.6, so the ionized gas must lie outside the dust obscuring the progenitor system. A WD inside the dust could ionize this gas if the dust is asymmetric, with low-density cavities. However, models in which an embedded WD supplies the required $Q_{\rm H}$ do not reproduce the SED, which favors a cooler $\sim4500\,{\rm K}$ central source. If a WD powered the emission, it must therefore have faded or been obscured before the {\it JWST} observations, because accretion stopped, its photosphere expanded, or a CE engulfed the binary. The persisting Pa$\alpha$ emission would then require gas that recombines over several years.

\subsection{Asymmetric Dust Geometries}

The spherical dust models give a much larger dust column than the SN shows along our line of sight in Na\,\textsc{i}~D absorption. Both the silicate shell and the wind+shell fit have a radial optical depth $\tau_V\approx17$--$18$ (Table~\ref{tab:dusty_fits}), and the inner wind alone carries $f_{\rm wind}\approx0.4$ of that optical depth, so $\tau_V\sim7$ inside the detached shell. A dusty spherical screen with $\tau_V\approx18$ would extinguish the SN by $A_V\sim13$~mag, and $\tau_V\approx9$ extinguishes the SN by $A_V\sim9$~mag. However, the $+10$~day spectrum, obtained on 2026 July 16, and early detections of the SN in optical emission are not reddened by that level \citep[see, e.g.,][]{Szalai2026}.

A likely explanation is destruction of dust by the SN shock and associated UV/X-ray emission. The inner edge of the shell is $R_{\rm in}\sim1.3\times10^{15}$~cm. At the $+10$~day epoch, a shock at the \ion{Fe}{3} absorption velocity of $\sim10^{4}$~\kms\ is at $9\times10^{14}$~cm and has not yet entered the shell. A shock at $3\times10^{4}$~\kms, more typical of the outer ejecta of a SN~Ia, is at $\sim3\times10^{15}$~cm. That radius is beyond $R_{\rm in}$ and within the inner wind, which extends to $\sim5\times10^{15}$~cm, but it is still inside the detached shell at $\sim10^{16}$~cm that contains $\sim98\%$ of the dust mass. For the progenitor system luminosity and $T_{\rm in}\sim790$~K at $R_{\rm in}$, silicate dust at $1500$~K would lie at a sublimation radius of $\sim3\times10^{14}$~cm, interior to the fitted inner edge. The SN continuum is much hotter, so the grains absorb with the UV efficiency $Q_{\rm UV}\sim1$ and cool in the IR. Following \citet[][their Eq.~13]{Metzger2023}, we find a silicate sublimation radius $r_{\rm s}\approx4.4\times10^{16}\,{\rm cm}\,L_{43}^{1/2}a_{\mu{\rm m}}^{-1/2}T_{\rm s,1700}^{-5/2}$, with $T_{\rm s}\approx1700$~K. For $L_{\rm UV}\sim10^{9}\,L_{\odot}$ ($L_{43}\approx0.4$) and $a\sim0.1$--$0.2\,\mu$m, the equilibrium radius is $\sim6$--$9\times10^{16}$~cm. In the $10$~days before the spectrum, light reaches only $\sim2.5\times10^{16}$~cm, short of this radius. Dust inside the light-travel radius is already above the sublimation temperature, $\sim3500$--$4000$~K at $10^{16}$~cm. For an $r^{-2}$ density profile, most of the line-of-sight optical depth lies near that inner edge, so sublimation can remove a large fraction of the column by $+10$~days, but dust outside $\sim2.5\times10^{16}$~cm is still unilluminated, and the surviving outer zone could remain optically thick assuming spherical geometry. Asymmetry at large projected radii can account for the lack of extinction if our line of sight passes through a lower column than the spherical model.

\begin{figure*}
    \includegraphics[width=\textwidth]{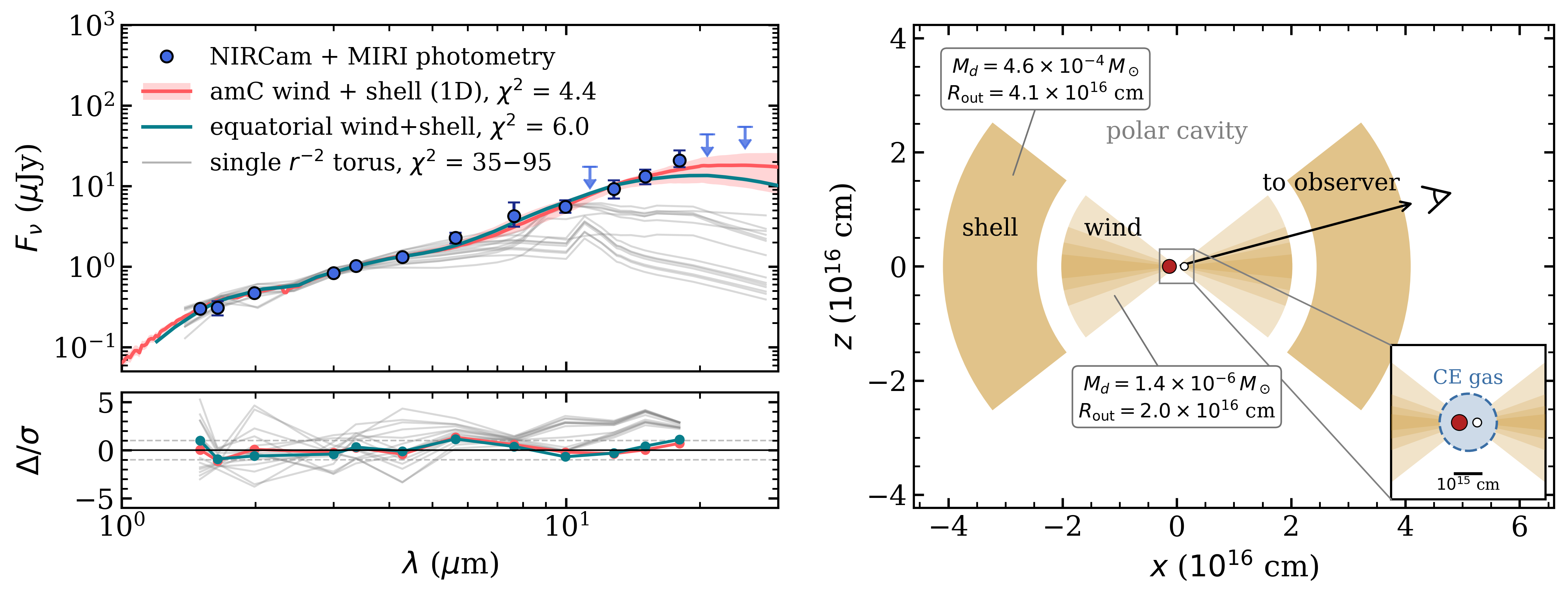}
    \caption{Left: 2D axisymmetric model fits to the progenitor system SED using RADMC-3D. We test the toroidal geometry from \citet{Uno2023b} and an equatorially enhanced inner wind resulting from a binary system, within an extended outer CSM shell formed from AGB mass loss. We find that a single $\rho \propto r^{-2}$ torus fits poorly ($\chi^2\sim35$--$95$), but the equatorial wind+shell can reasonably fit the SED ($\chi^2\sim6$), though not as well as the spherical wind+shell model. Right: We show a possible configuration of the CSM surrounding the binary system. In this picture, the dust shell would likely result from enhanced AGB mass loss, and strong binary interactions shape the inner wind. Eventually, a partially ejected or bound CE can supply the close-in CSM the SN interaction requires. Such a configuration can create an extended H$\alpha$ nebula surrounding the progenitor system from the WD's ionizing flux.
    }\label{fig:cartoon}
\end{figure*}

To assess whether asymmetric, equatorially concentrated dust can reproduce the SED, we create a coarse, low-resolution grid of 2D axisymmetric dust radiative transfer models using RADMC-3D \citep{Dullemond2012}. We test the torus profile developed for SN\,2020uem by \citet{Uno2023b}. We create $\sim$200 models spanning half-opening angles of 10--90$^{\circ}$, equatorial optical depths $\tau_V = 2$--150, inner-edge temperatures of 450--790\,K and ten inclinations from pole-on to edge-on ($10^6$ photon packages), for amorphous carbon, and \citet{Ossenkopf1992} warm silicates with 15\% Al$_2$O$_3$. Across the range of torus opening angles, inner radii and dust optical depths, we find that a purely equatorial dust configuration cannot fit the observed SED, with $\chi^2>30$ and $>3\sigma$ flux deficits in 12--18\,${\rm \mu m}$ (Figure \ref{fig:cartoon}). This applies across both dust compositions, and the fit only improves as the opening angle approaches 90$^{\circ}$, which is the spherically symmetric dust model. These fits indicate that a single continuous toroidal dust geometry (with $\rho \propto r^{-2}$) may be unlikely for SN\,2026sqf.

Motivated by multiple potential dust components from a binary system, we also test a 2D axisymmetric geometry in RADMC-3D by replacing the inner wind of the wind+shell model with an equatorially concentrated outflow and polar cavities. We use the radial profile of the best-fitting carbon wind+shell model and remove all dust above and below latitudes of half-angle $\theta_c$. We enhance the inner wind density by a factor $A(\theta)=1+C\exp[-(\cos\theta/\sin h)^2]$, where $\theta$ is the polar angle, $C$ is a density contrast factor, and $h$ is an angular normalization factor. Over a grid of $\theta_c=45$--$60^{\circ}$, $h=5$--$20^{\circ}$ and $C=10$--$30$, the best model has $\theta_c=52^{\circ}$, $C=10$ and $h=20^{\circ}$, with the total optical depth scaled up by 20\%. It reaches $\chi^2=6.0$ at an inclination of $75^{\circ}$ from the pole, compared with $\chi^2=4.4$ for the spherical model (Figure \ref{fig:cartoon}).  Relative to the spherical wind, the wind density is enhanced by a factor of 1.9 at the equator, and the wind and shell contain $1.4\times10^{-6}$ and $4.6\times10^{-4},M_{\odot}$ of warmer than 100\,K dust, respectively. 

Asymmetry may be possible in the dust we trace with the IR SED, but it is not strictly necessary. Further asymmetries may also exist in the progenitor system, which cannot be traced by the dust. For instance, the inner ($r <10^{15}\,{\rm cm}$) H-rich CSM around the progenitor system may be equatorial and dust-free. This could happen if it was dynamically ejected in the last years before explosion, which should preferentially result in a circumbinary disk, and may be shock-heated by CE ejecta, the WD, or may not have had sufficient time to form dust (inset in Figure \ref{fig:cartoon}). Spectropolarimetric observations of SN\,2026sqf can reveal such asymmetries, which should easily produce linear polarizations of $\sim1\%$, and can test whether this dust-free or opaque disk exists. Such observations exist for SN\,2018evt and SN\,2020uem, with both finding evidence for significant asymmetry \citep{Yang2023, Uno2023a, Uno2023b, Wang2024}. We caution that our 3D models are coarse, and treat the above results qualitatively. 

\subsection{Dust Budget and Pre-explosion Mass Loss}

\begin{figure}
    \includegraphics[width=\columnwidth]{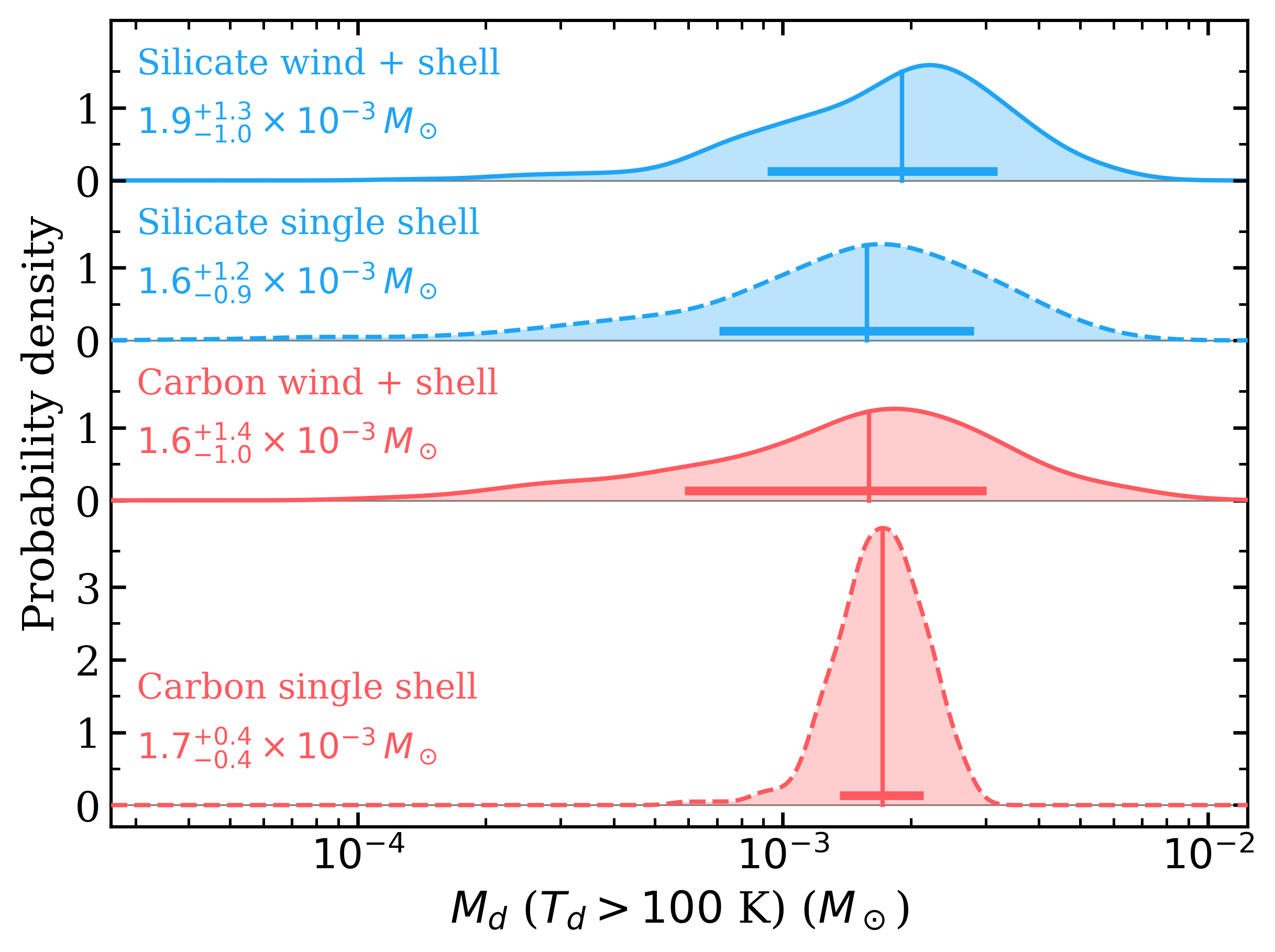}
    \caption{Posterior distributions of warm ($T_d>100\,{\rm K}$) dust mass around the progenitor system of SN\,2026sqf assuming silicate-rich ({\it blue}) or carbon-rich ({\it red}) dust. The 1.5--18\,{$\rm \mu m$} SED only constrains dust warmer than $\sim100\,{\rm K}$, and we show the corresponding dust masses for each family of fitted models. Both the dust compositions require $M_d\sim1$--$2.5\times10^{-3}\,{M_{\odot}}$ of warm dust. This extends to $r\sim5\times10^{16}\,{\rm cm}$ for silicate dust, or $r\sim10^{17}\,{\rm cm}$ for carbon dust.}\label{fig:dust_mass}
\end{figure}

We estimate the dust mass for each posterior sample as $M_d = 4\pi R_{\rm in}^2\,(\tau_V/\kappa_V)\int\eta(y)\,y^2\,dy$, integrating only over dust warmer than $100$\,K. Colder dust emits mostly beyond $20\,{\rm \mu m}$, which we cannot constrain with the MIRI non-detections, so its mass is set by the poorly constrained outer radius. We obtain a consistent warm dust mass across the dust compositions and geometries, as shown in Figure \ref{fig:dust_mass}. For the wind+shell models, we obtain $M_d = 1.9^{+1.3}_{-1.0}\times10^{-3}\,M_\odot$ for silicates and $1.6^{+1.4}_{-1.0}\times10^{-3}\,M_\odot$ for amorphous carbon, with $\gtrsim 98\%$ of the warm dust mass in the outer shell. These models infer an inner dust radius of $R_{in} = 1.28_{-0.04}^{+0.05} \times 10^{15}\,{\rm cm}$ for silicates, and $R_{in} = 1.10_{-0.27}^{+0.37} \times 10^{15}\,{\rm cm}$ for amorphous carbon, with an inner dust temperature of $\sim 790$--$850\,{\rm K}$, which is well below the sublimation temperatures of both species. For a constant $v_w = 50\,{\rm km\,s^{-1}}$, the dust mass-loss rate was $\sim10^{-5}\,M_\odot\,{\rm yr^{-1}}$ (silicate) or $\sim4\times10^{-6}\,M_\odot\,{\rm yr^{-1}}$ (amorphous carbon) when the outer shell was ejected a few hundred years ago, and fell by factors of $\sim10$ and $\sim300$, respectively, in the inner wind. The single shell fits agree with the warm dust masses within uncertainties (Table \ref{tab:dusty_fits}). Therefore, all models point to a dust mass-loss rate that was higher in the past, if $v_w$ is constant. Assuming a constant gas-to-dust ratio of $\psi = 100$, our warm dust mass implies a CSM mass of $\sim 0.15\,M{\odot}$ from $\sim10^{15}$--$10^{17}\,{\rm cm}$.

\section{Progenitor Systems of SNe Ia-CSM}
\label{sec:discussion}

The progenitor system SED is difficult to reconcile with a steady wind from a single AGB star or red supergiant. The central source is both hotter and more luminous than a typical AGB star ($\sim4500$~K, $\sim5\times10^{4}\,L_{\odot}$), and the warm dust ($\sim10^{-3}\,M_{\odot}$), concentrated near $10^{16}$~cm and ejected over the last few hundred years, points to a short-lived episode of enhanced mass loss. The same combination appears in CE remnants. Luminous red nova remnants remain cool, luminous, and dust-obscured for years to centuries after a stellar merger \citep{Tylenda2011, Karambelkar2026}. The dust temperature, dust optical depth along the line-of-sight, and dust mass of the SN\,2026sqf progenitor system are also consistent with the properties of stellar merger remnants presented in \citet{Karambelkar2026}, and simulations of CE evolution also show dust formation in such systems \citep{Glanz2018, BermudezBustamante2024}. ``Water-fountain'' sources have ejected a large fraction of their envelopes within the last few tens to a few hundred years, which \citet{Khouri2021} identify as CE events in progress or just completed, with mass-loss rates comparable to the gas rate implied here. The progenitors of the intermediate-luminosity red transients SN\,2008S and NGC\,300-OT were likewise optically obscured mid-infrared sources of a few $\times10^{4}\,L_{\odot}$ \citep{Botticella2009, Thomson2009, Khan2010}. For SN\,2026sqf, we note the presence of a similar pre-explosion mid-IR luminous source, suggesting the presence of a recently ejected dusty CE around a luminous cool photosphere. The SN\,Ia-CSM spectrum suggests that this CE is produced via interaction with a WD, with CSM that could be formed from AGB winds and a bound or ejected CE, motivating the CE channels discussed below.

Broadly, the explosion channels of SNe\,Ia-CSM remain unclear, with the classical non-degenerate-donor scenario accounting for at most $\lesssim5$--6\% of ``normal'' SNe\,Ia \citep{Gilfanov2010, Tucker2020}. The extraordinary amount of CSM surrounding SNe Ia-CSM may be produced by CE evolution of a WD and a non-degenerate donor such as a subgiant or MS star \citep{Meng2017, Cui2022b}, an AGB star ($M_{i} \lesssim 8\,M_{\odot}$) or even a massive star ($M_{i} \gtrsim 8\,M_{\odot}$; \citealt{Ablimit2021, Hiramatsu2026arXiv260712040H}). The explosion itself could be assisted by the CE, either through a core merger of a donor and WD \citep{Kashi2011}, accretion onto the WD \citep{Hamuy2003, Meng2017}, or even an inner binary WD merger in a triple scenario \citep{Glanz2021, Hamers2022}. We explore some proposed channels below.

\subsection{Single Degenerate WD Explosion}

The standard single degenerate (SD) model, proposed for the prototypical Type Ia-CSM SN\,2002ic \citep{Hamuy2003}, involves a WD accreting above the critical stable nuclear burning rate $(\dot{M}_{\rm cr}\sim7\times10^{-7}\,{M_{\odot}\,{\rm yr}^{-1}}$ for a $1.3\,{M_{\odot}}$ WD; \citealt{Hachisu1999}), whose envelope expands to $\sim0.1\,R_{\odot}$ and cools to $\sim1$--$3\times10^{5}\,{\rm K}$, and thus drives an optically thick wind (OTW) through radiation pressure. The gas mass-loss rate implied by our dust mass-loss rate, $\gtrsim10^{-4}\,{M_{\odot}\,{\rm yr}^{-1}}$, is more than two orders of magnitude above $\dot{M}_{\rm cr}$, so a WD receiving a comparable mass-transfer rate should enter the OTW phase. The luminosity of such a system is given by $L = XQ_H\dot{M}_{\rm cr} \sim 5.2\times10^4\,L_{\odot}$ for $Q_H=6.4\times10^{18}\,{\rm erg\,g^{-1}}$, the energy released by H-burning, hydrogen mass fraction $X=0.7$, and $\dot{M}_{\rm cr}$ quoted above for a near-$M_{\rm ch}$ WD. While this is a reasonable match for the observed luminosity of the progenitor system, the predicted photospheric appearance of the WD is inconsistent with the $4500\,{\rm K}$, $R_{\rm BB}\sim380\,R_{\odot}$ central source heating the dust. At fixed bolometric luminosity, a $1$--$3\times10^{5}\,{\rm K}$ source reprocessed by dust emits $\sim10^{3}$--$10^{5}$ times less flux at $1.5\,\mu{\rm m}$ than a $4500\,{\rm K}$ one.  

We also test whether a supersoft X-ray source, which is expected for a short phase during the evolution of the OTW model \citep{Hachisu2010}, can reproduce the needed input source. The X-ray to optical ionizing flux supplied by the WD would likely also drive nebular line emission, like the H$\alpha$ nebula we observe. We create composite spectra of a hot WD ($10^5$--$10^6$\,K blackbody), a cool ($\lesssim 4000\,{\rm K}$) AGB star, and nebular emission to test which combinations could reproduce the required central source the SED needs. We find that unless the WD has puffed up into a $\sim6000\,{\rm K}$ supergiant-like appearance due to excess mass transfer \citep{Nomoto1979}, and supplies  ~65–80\% of the light, the composite WD-AGB spectrum severely under-predicts the observed NIR flux by 1--3 mag ($\chi^2 > 400$). Moreover, \citet{Cui2022a} find that at high accretion rates, the OTW may be difficult to sustain and a CE forms instead. If the companion star is instead a yellow supergiant as implied ordinarily by the progenitor system $T_{\rm eff}$ and $\log(L/L_{\odot})$, we also expect CE evolution to proceed before the WD has accreted enough mass to explode.

\subsection{Common Envelope Wind}

CE evolution is a common stage of binary evolution and can occur at almost any stellar age, with inspiral typically happening on a dynamical timescale \citep{Ivanova2013}. In particular, a white dwarf can enter a CE with a main-sequence star, a giant, or an AGB star. The common envelope wind (CEW) model \citep{Meng2017} modifies the standard SD model, in which the binary system with a WD and a subgiant or MS donor, with excess mass transfer, is engulfed in a low-density CE. The WD burns hydrogen steadily at $\dot{M}_{\rm cr}$ at the base of the envelope, and the low density and differential co-rotation of the CE lead to a long spiral-in timescale ($\sim10^5$--$10^6\,{\rm yr}$) within which the WD reaches $M_{\rm ch}$ and the resulting thermonuclear explosion interacts with CSM formed from the CE. In this model, the luminosity is set by the WD mass, with steady burning at $\dot{M}_{\rm cr}$ giving $\log L/L_{\odot}=4.74$ at $1.38\,{M_{\odot}}$. Thus, the observed luminosity requires $M_{\rm WD}\gtrsim1.3\,{M_{\odot}}$, as expected for a WD about to explode. 

1D Hydrodynamical simulations by \citet{Cui2022b} show that the resulting CE system is a cool, extended object with $R\sim250\,R_{\odot}$, $T_{\rm eff}\sim5000$--$6300\,{\rm K}$ and $\log L/L_{\odot}\sim4.2$--$4.4$ even for envelope masses of only $10^{-3}$--$10^{-2}\,{M_{\odot}}$, which is broadly similar to the central source of the SN\,2026sqf progenitor system, but slightly hotter and more compact. The outer layers of the CE are expected to be approximately spherical. The envelope is pulsationally unstable and loses mass through pulsation-driven ejections at $50$--$80\,{\rm km\,s^{-1}}$ \citep{Cui2022b}. Dynamical CE ejection in the final years before explosion \citep{Meng2026} can also produce the large observed inner ($r \lesssim 10^{16}\,{\rm cm}$) H-rich CSM. Further, \citet{Cui2022b} find that the mass ejection rate falls as the envelope is depleted, which would imply that the {\it JWST} observations trace the tail end of this mass loss in the last $\sim1000$ years. Assuming a gas-to-dust ratio ($\psi$) of 100, the progenitor system would require $\sim0.15\,{M_{\odot}}$ of CSM lost $10$--$1000$ years before explosion, within the range of CE masses at explosion of $0.1$--$2\,{M_{\odot}}$ found by \citet{Meng2017}. 

However, $\psi$ is expected to scale roughly inversely with metallicity.
For a solar value of $\psi_{\odot}\sim150$--$240$ and the local
metallicity of $\sim0.3\,Z_{\odot}$, $\psi\sim500$--$800$, implying a CSM
mass of $\sim0.75$--$1.2\,M_{\odot}$ lost within the last few centuries. In
the CEW model, this material must be supplied through the CE, requiring
either a CE of $\gtrsim1\,M_{\odot}$ or mass transfer at a few
$\times10^{-3}\,M_{\odot}\,\mathrm{yr^{-1}}$ over this period.
\citet{Meng2018} proposed that SNe Ia-CSM indeed arise from CEW systems with
CE masses of $\sim1\,M_{\odot}$. However, \citet{Song2020} find that for a
$0.6\,M_{\odot}$ CE, the high density near the companion causes the binary
to spiral in within a few hundred years, likely leading to a merger before
the WD can grow to $M_{\rm Ch}$. Moreover, hydrodynamical simulations by
\citet{Cui2022b} show that the CE is pulsationally unstable and sheds mass
in recurrent ejections, such that its mass cannot significantly exceed
$\sim0.003\,M_{\odot}$. Therefore, supplying the inferred CSM mass over an extended region ($\sim10^{16}$--$10^{17}\,{\rm cm}$), in a potentially low-metallicity environment could be difficult for a CEW.

\subsection{Core Degenerate Channel}

Finally, the core degenerate (CD) model proposes that the WD and the hot degenerate core of an AGB companion merge as a result of CE evolution, and the merged remnant explodes \citep{Sparks1974, Livio2003, Kashi2011}. Simulations of WD mergers, and WD-AGB mergers roughly agree with the $T_{\rm eff}$ and $\log(L/L_{\odot})$ of the progenitor system before explosion \citep{Schwab2016, Wu2026}.

Under the CD scenario, the CSM shells could form during a partial CE ejection, after which the WD and the AGB core spiral towards a merger, possibly aided by a circumbinary disc formed from fallback material \citep{Kashi2011}. In the standard CD model, the rapidly rotating merger remnant explodes only after spinning down, potentially $\sim10^{5}$--$10^{6}$\,yr later \citep{Ilkov2012}, by which time CE ejecta at $50\,{\rm km\,s^{-1}}$ would lie at $1.5\times10^{19}$\,cm, which is beyond the observed warm dust. Moreover, off-center carbon ignition on the WD could result in an ONe core and avoid SN Ia. Alternatively, the explosion could follow the merger within months to years in a violent prompt merger, as proposed for PTF\,11kx \citep{Soker2013}. Their model requires $M_{\rm core}+M_{\rm WD}\gtrsim2\,M_{\odot}$ and a WD denser than the core. Carbon-ignited violent mergers appear to require massive primary WDs \citep{Pakmor2012, Pakmor2026}, but helium-ignited detonations can explode lower-mass WDs when a sufficiently massive He layer is present \citep{Pakmor2021, Glanz2025b}. Whether the He supplied by the AGB shell can lead to a violent merger explosion requires dedicated simulations to confirm. The envelope that remains bound after the dynamical inspiral may expand and form dust, driving a slower wind that removes it over $\sim10^{5}$\,yr \citep{Glanz2018}. In this picture, the merger would terminate a self-regulated CE phase lasting centuries, rather than following a dynamical ejection within $\sim30$\,yr as in \citet{Soker2013}. Whether SN\,2026sqf is thermonuclear or core-collapse therefore remains unclear, and further modelling is needed to test ignition in the WD--AGB-core configuration and to predict the subsequent ejecta--CSM interaction.

We hypothesize a prompt explosion from the merger of an interacting WD-AGB system to explain the observed dust and CSM properties of SN\,2026sqf, if it is thermonuclear. In this scenario, the bulk of the pre-explosion mass loss as inferred by the wind+shell dust model would result from variable mass loss from the AGB star, with binary interaction shaping the geometry of the CSM. The inferred dust mass-loss rates over the last century (Figure \ref{fig:two_shell_structure}) are largely consistent with observations of field AGB stars. The older centuries--millennia dust mass-loss rates require an enhancement of the AGB winds, likely aided by a binary companion. The warm dust mass of $\sim1.5\times10^{-3}\,M_{\odot}$ which implies a total CSM mass of $\sim0.15\,M_{\odot}$, assuming $\psi=100$ could be easily supplied by a $3$--$4\,M_{\odot}$ AGB star. Accretion onto the WD could intensify $\sim$100--200\,yr before explosion as the interaction between the AGB wind and the WD strengthens, potentially leading to the formation of a surrounding gaseous halo \citep{Prust2024a, Prust2024b}, modifying the wind morphology and potentially the net mass-loss rate from the binary \citep{Saladino2018}, while its UV radiation could suppress dust formation. The declining dust mass-loss history inferred from the SED would then reflect a drop in the dust-to-gas ratio, potentially accompanied by changes in the total mass-loss rate. The accreting WD could also power the compact H$\alpha$ and Pa$\alpha$ emission through low-density, likely polar, openings in the dust.  Within the last few years before explosion, the WD is engulfed in a CE, which shuts off the ionizing source and produces the luminous ($\log L/L_\odot \approx 4.7$), $\sim$4500\,K photosphere, with too little time for substantial new dust to form. Inspiral within the CE over several dynamical times would lead to a merger that needs to promptly ignite the WD, leading to the SN. A CE ejection before the merger could result in the dense, possibly asymmetric inner CSM which powers the early interaction. Nebular phase spectra and CSM mass measurements of SN\,2026sqf can help distinguish between these explosion mechanisms. This sequence is consistent with the illustrative geometry in Figure \ref{fig:cartoon}, with an extended shell from earlier AGB mass loss surrounding an inner wind shaped by binary interaction and a compact, potentially dust-free region of recent CE ejecta.

\section{Conclusions}
\label{sec:conclusions}

In this paper, we characterize the candidate progenitor system SN\,2026sqf -- the nearest Ia-CSM to date, with the first direct detection of a progenitor system from {\it HST} and {\it JWST} imaging \citep{Szalai2026, Rehemtulla2026}. We model its 1--25\,${\rm \mu m}$ SED using dust radiative transfer, and find a hot $(\sim4500\,{\rm K})$, luminous source $(\log(L/L_{\odot})\sim4.72)$ heating extended dust ($\sim10^{16}$--$10^{17}\,{\rm cm}$), with a dust mass of $\sim1.5\times10^{-3}\,M_{\odot}$ warmer than 100\,K. Our main findings are summarized as follows:

\begin{enumerate}
    \item We align pre-explosion {\it HST} and {\it JWST} imaging of the explosion site of SN\,2026sqf obtained 30--0.5\,yr before the SN to high-resolution {\it HST} imaging of the SN, and find a point source consistent with the SN position within $1\sigma$ of the astrometric uncertainty, and a chance coincidence probability of $\sim0.3\%$.
    \item We perform crowding-limited photometry of the progenitor system using {\tt DOLPHOT} and {\tt starbugII} and obtain a rising SED in the IR, which can be fit by three blackbody components. We interpret this as a central source heating warm inner and cold outer dust. The progenitor system lies on the luminous end of the carbon AGB branch in the F150W-F200W CMD.
    \item Using the spherically symmetric dust radiative transfer code {\tt DUSTY}, we find that silicate- or carbon-rich dust can fit the SED roughly equally well. In both cases, the high luminosity ($\sim 5 \times 10^4\,{L_{\odot}}$) and temperature ($\sim4500\,{\rm K}$) we infer for the central dust heating source are also anomalous for a single AGB star, instead being similar to those of a red supergiant or cool yellow supergiant. While carbon-rich dust strongly favors a shallow density profile ($\rho \propto r^{-0.5}$), certain silicate dust compositions could describe the dust with a steady wind profile, though shallower profiles ($\rho \propto r^{-1.3}$) are weakly favored.
    \item Modeling the CSM as an inner steady wind and an outer shell (both $\rho \propto r^{-2}$), we obtain a comparably good fit, and find a rise in density above the inner wind at a few $\times\,10^{16}\,{\rm cm}$. For a wind velocity of $50\,{\rm km\,s^{-1}}$, this corresponds to a drop in the dust mass-loss rate from $\sim10^{-7}$ to $\sim10^{-6}\,M_{\odot}\,{\rm yr^{-1}}$ $\sim65\,{\rm yr}$ ago for silicate dust, and from $\sim4\times10^{-6}$ to $\sim10^{-8}\,M_{\odot}\,{\rm yr^{-1}}$ $\sim200\,{\rm yr}$ ago for carbon dust. We obtain a warm dust mass of $\sim 1.5\times10^{-3}\,M_{\odot}$ for both compositions, with $\gtrsim98\%$ concentrated in the outer shell. 
    \item We propose that the detected progenitor system is likely a binary system of a WD and an AGB star undergoing CE evolution. If thermonuclear, SN\,2026sqf could result from a violent merger of the WD with a degenerate AGB core, with the pre-explosion dust formed as a result of binary-enhanced AGB winds. The extended dusty CSM, with a mass $\sim0.2\,M_{\odot}$ at $\psi=100$, can be the slow AGB-like wind that follows the dynamical ejection once dust forms \citep{Glanz2018}. A bound or dynamically ejected CE in the months--years before the explosion could supply the confined CSM the SN interaction requires. Broadly, the core degenerate channel or the common envelope wind channel could explain some of the properties of the progenitor system, and dedicated simulations could test consistency with the observed CSM, dust and stellar parameters. 
\end{enumerate}

Future multiwavelength observations of SN\,2026sqf will be crucial to distinguish between explosion mechanisms, verify its origin as a thermonuclear SN, and probe different phases of the progenitor mass-loss history. In particular, polarimetry can reveal asymmetries in the CSM, and nebular phase spectra can distinguish between core-collapse and thermonuclear explosion models through the presence or absence of Fe-group elements. Late-time nebular IR spectra will also be important to study both the composition of the pre-existing dust and new dust formed by the SN itself -- contributing significantly to the dust budget arising in older stellar populations.

\section*{Acknowledgments}

A.S. and C.D.K. gratefully acknowledge support from the NSF through AST-2432037, the HST Guest Observer Program through HST-SNAP-17070 and HST-GO-17706, and from JWST Archival Research through JWST-AR-6241 and JWST-AR-5441. W.J.-G.\ is supported by NASA through Hubble Fellowship grant HST-HF2-51558.001-A awarded by the Space Telescope Science Institute, which is operated for NASA by the Association of Universities for Research in Astronomy, Inc., under contract NAS5-26555. H.G. acknowledges support from the Sherman Fairchild Foundation, the Walter Burke Institute for Theoretical Physics at Caltech, and the Zuckerman STEM Leadership Program. ACG acknowledges support by The Brinson Foundation through a Brinson Prize Fellowship grant. The Hiramatsu Time-Domain Explosions (Hi-TiDEs) group at the University of Florida is supported by STScI grants HST-GO-17770.002, JWST-GO-12468.001, and JWST-GO-09964.001. M.R.D. acknowledges support from NSERC through grant RGPIN-2025-06224, the Canada Research Chairs Program (CRC-2023-00127), the Ontario ERA program (ER22-17-164) and the Dunlap Institute at the University of Toronto. AL acknowledges the support of the Natural Sciences and Engineering Research Council of Canada (NSERC) through grant reference numbers RGPIN-2021-03046 and RGPIN-2026-07024.

% HST
This research is based on observations made with the NASA/ESA Hubble Space Telescope obtained from the Space Telescope Science Institute, which is operated by the Association of Universities for Research in Astronomy, Inc., under NASA contract NAS5-26555. These observations are associated with programs 5479, 6639, 8645, 9892, 16691, 17070, 17506, and 18008.
% JWST
This work is based in part on observations made with the NASA/ESA/CSA James Webb Space Telescope. The data were obtained from the Mikulski Archive for Space Telescopes at the Space Telescope Science Institute, which is operated by the Association of Universities for Research in Astronomy, Inc., under NASA contract NAS5-03127 for JWST. These observations are associated with programs 9246 and 3295. 

% Keck
Some of the data presented herein were obtained at Keck Observatory, which is a private 501(c)3 non-profit organization operated as a scientific partnership among the California Institute of Technology, the University of California, and the National Aeronautics and Space Administration. The Observatory was made possible by the generous financial support of the W. M. Keck Foundation. The raw Keck Observatory data presented herein, once public, can be accessed from the Keck Observatory Archive (KOA), which is operated by the W. M. Keck Observatory and the NASA Exoplanet Science Institute (NExScI), under contract with the National Aeronautics and Space Administration.
The authors wish to recognize and acknowledge the very significant cultural role and reverence that the summit of Maunakea has always had within the Native Hawaiian community. We are most fortunate to have the opportunity to conduct observations from this mountain.

\software{{\tt LPipe} \citep{Perley19},
{\tt DOLPHOT} \citep{Dolphin2000, Dolphin16},
{\tt pypeit} \citep{pypeit:joss_pub},
{\tt jwst123} \citep{Suresh2026},
{\tt hst123} \citep{Kilpatrick2021},
{\tt JHAT} \citep{Rest23},
{\tt astrodrizzle} \citep{Astropy18, Astropy2022},
{\tt jwst} \citep{Bushouse25},
{\tt starbugII} \citep{Nally2023},
{\tt STPSF} \citep{Perrin2012,Perrin14},
{\tt dynesty} \citep{Speagle2020},
{\tt DUSTY} \citep{Ivezic97},
{\tt RADMC-3D} \citep{Dullemond2012},
\texttt{OverCite} \citep{Shariat2026}.}

\facility{Keck:I (LRIS), HST (WFPC2, ACS, WFC3), JWST (NIRCam, MIRI)}

\section*{AI Disclosure Statement}

Claude Opus 5.5 (Anthropic) was used to assist code
development, analysis, and figure preparation. The authors verified all results and accept responsibility for the intellectual integrity of the presented work. All text was written by the authors.

\appendix
\section{Caveats on the {\tt DUSTY} SED modeling}
\label{appendix:caveats}

\begin{figure}
    \includegraphics[width=\columnwidth]{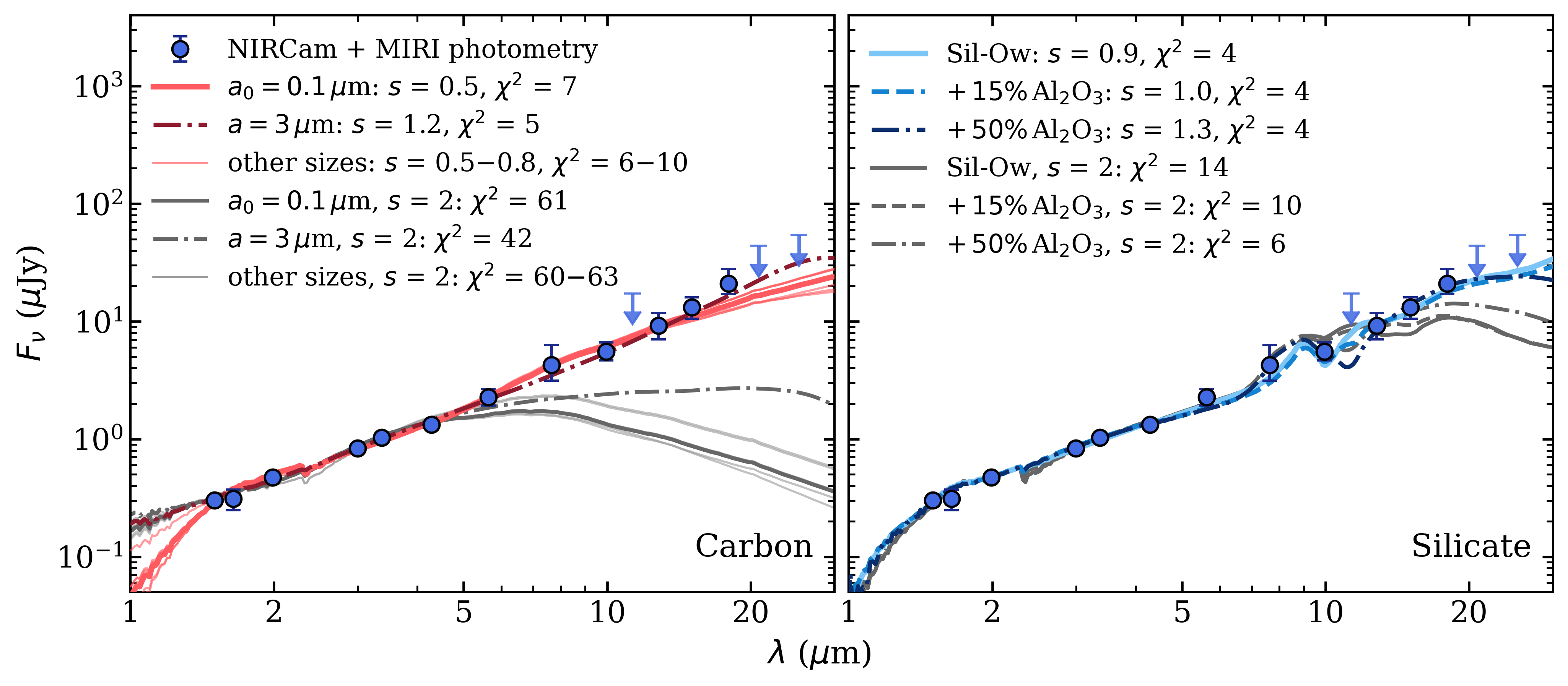}
    \caption{Impact of varying the grain distributions and composition on the SED fit. We find that steady wind models significantly underpredict the MIR flux for carbon-rich dust, while certain silicate grain compositions (silicates with 50\% alumina by mass) can fit the SED even with $s=2$ with a weak preference for $s<2$.}\label{fig:grains}
\end{figure}

{\tt DUSTY} offers several dust species which can be combined in different proportions, with different overall grain size distributions to model the progenitor system SED. Hence, we test whether the shallow density profile ($\rho \propto r^{-s}$ with $s<2$) is an artefact of the assumed grain composition and properties. For the amorphous carbon model, we test multiple grain size distributions based on observations of carbon-rich AGB stars such as IRC+10216 \citep{Jura1994, Ivezic1996, Groenewegen1997} and SMC carbon stars \citep{Srinivasan2011, Nanni2016}, and those inferred from or used to model dusty stellar mergers \citep[e.g., V1309sco and V838 Mon;][]{Nicholls2013, Woodward2021, Karambelkar2026} and common-envelope systems \citep{Iaconi2020, BermudezBustamante2024}. The distributions that reasonably fit the SED $(\chi^2 < 10)$ require $s \sim 0.5$--$0.8$, with very large grains ($\sim 3\,{\rm \mu m}$) requiring $s \sim 1.2$. However, we note that the $3\,{\rm \mu m}$ grain model requires $T_{\rm in}\sim1850\,K$ which is close to the sublimation temperature of carbon dust. We strongly disfavour a steady wind ($s=2$) for carbon dust, which significantly underpredicts the MIR flux (Figure \ref{fig:grains}). We cannot constrain the grain size beyond noting that distributions with sizes $0.005$--$0.25\,{\rm \mu m}$ or V1309sco-like $3\,{\rm \mu m}$ grains fit the SED well $(\chi^2 < 10)$ and single-sized grains with $0.3$--$1.0\,{\rm \mu m}$ are disfavoured ($\chi^2 > 20$).

For silicate-rich dust, we held the size distribution fixed (0.005–0.25\,${\rm \mu m}$ grains) and varied the alumina (${\rm Al_2O_3}$) content, using warm circumstellar silicates (Sil-Ow; \citealt{Ossenkopf1992}) with 0\%, 15\% and 50\%  ${\rm Al_2O_3}$. All three fit equally well ($\chi^2\sim4$), but s increases with alumina content, from 1.0 to 1.3 to 1.7. We show the resulting SED fits of these dust compositions in Figure \ref{fig:grains}. However, at $50\%$ alumina, an $s = 2$ profile would require $\gtrsim2\,M_{\odot}$ of solar-metallicity gas to supply the aluminium in the warm ($> 100 K$) dust, which could be even higher if the progenitor system metallicity is lower. Nevertheless, we conclude that $s < 2$ is robust for carbon dust, but for silicate it depends on the composition and is only weakly favored.

\begin{figure}
    \includegraphics[width=\columnwidth]{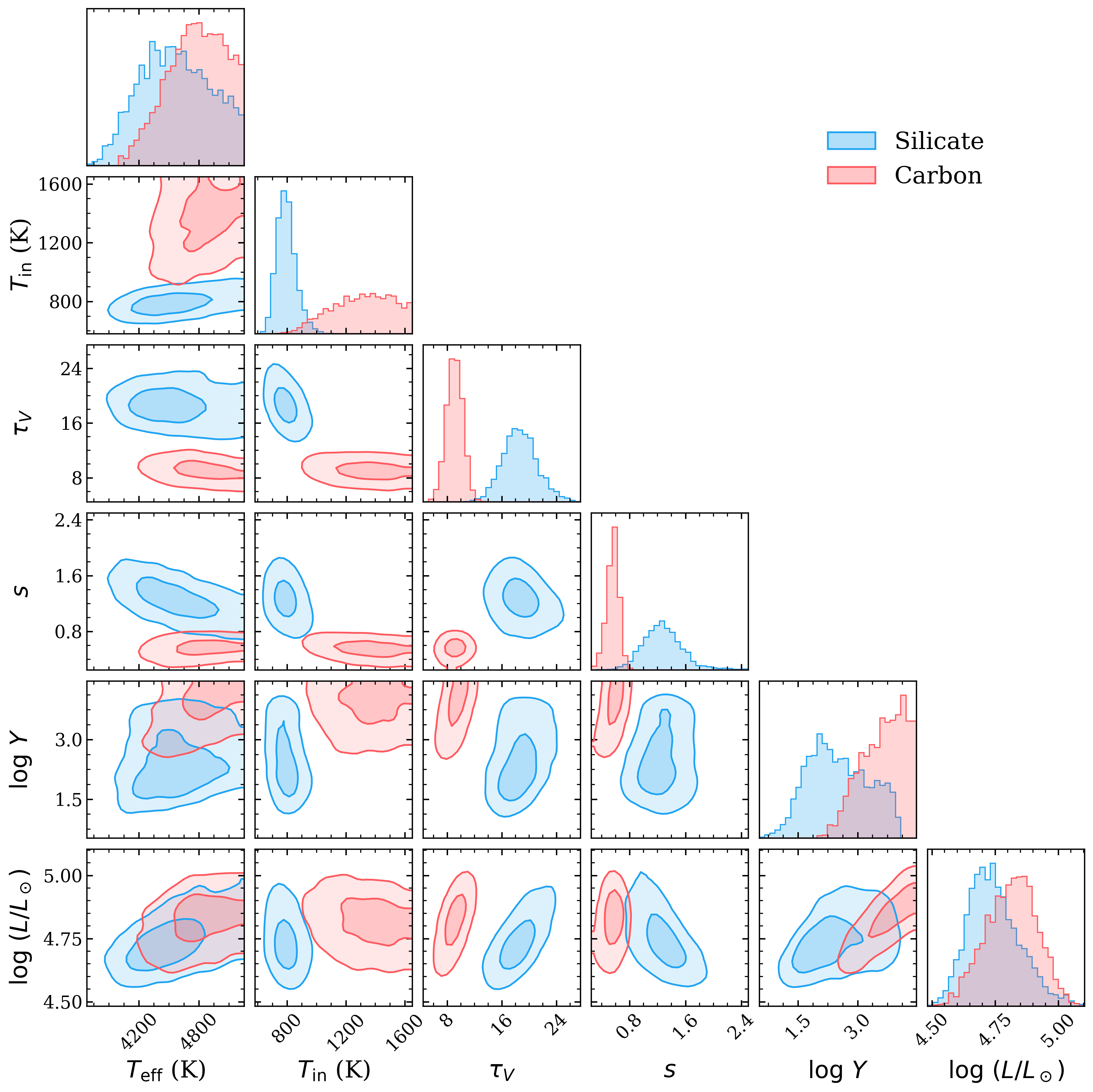}
    \caption{Posterior distributions of the single-shell silicate and carbon models.}\label{fig:corner}
\end{figure}

\bibliographystyle{apj}
\bibliography{references}

\end{document}